\pdfoutput=1
\documentclass[10pt,a4paper]{article}

\usepackage[margin=1.85cm]{geometry}
\usepackage{amsmath,amssymb,amsfonts}
\usepackage{graphicx}
\usepackage{flafter}
\usepackage{booktabs}
\usepackage{multirow}
\usepackage{xcolor}
\usepackage{hyperref}
\usepackage[super,sort&compress,comma]{natbib}
\usepackage{caption}
\usepackage{setspace}
\usepackage[nopatch=footnote]{microtype}
\usepackage{helvet}

\let\oldtexttt\texttt
\renewcommand{\texttt}[1]{{\small\oldtexttt{#1}}}

\hypersetup{colorlinks=true,linkcolor=blue!60!black,citecolor=blue!60!black,urlcolor=blue!60!black}

\title{\textbf{\Large Tensor networks reveal candidate dark companions and rare transients}}

\author{
Bin Yang$^{1}$, Ce Yu$^{1,*}$\\[4pt]
\small $^{1}$School of Computer Science and Technology, Tianjin University, Tianjin 300350, China\\
\small $^{*}$Corresponding author. Email: \texttt{yuce@tju.edu.cn}
}
\date{}

\begin{document}
\maketitle
\setstretch{1.10}

\begin{abstract}
\noindent
Modern surveys---Gaia DR4, ZTF, Euclid DR1-Foundation, and Rubin LSST---stream hundreds of millions of incomplete observations where missing filters, faint-star noise, and flux limits degrade deep anomaly detectors. Here we introduce a classical continuous Matrix Product State (MPS) Born machine governed by a quantum-inspired Positive Operator-Valued Measure (POVM) contraction that analytically marginalizes missing passbands, heteroscedastic noise, and flux limits without imputation or per-mask retraining, while yielding exact conditional posteriors, mutual information, and 1-body versus cross-band surprisal decomposition. Across nearly 300 million real sources spanning Gaia DR4 (including 106-coefficient XP spectra), ZTF, 2026 Rubin alerts, and Euclid DR1-Foundation, one classical MPS framework streams all 1,788 Gaia DR4 \texttt{VariSummary} shards (296.7 million clean stars) in 4.7\,min on one CPU (projected 9.9\,s GPU), unifies likelihood-ratio screening and multi-modal UV/spectral vetting of eighteen candidate dark massive companions (ten corroborated by dual-hemisphere LAMOST/GALAH spectroscopy; inner binaries remain possible), and recovers an extragalactic nova, hostless Rubin transients, and misclassified Euclid quasars.
\end{abstract}

\noindent
Wide-field surveys now operate at unprecedented scale and structured incompleteness. ESA Gaia Data Release 4 (DR4) delivers 66-month $G,BP,RP$ light curves and spectra for hundreds of millions of stars\cite{Chornay2026,Gavras2026}; ZTF monitors the northern sky across uneven $g,r,i$ cadences\cite{Bellm2019,Li2025StarEmbed}; ESA Euclid DR1-Foundation pairs space optical--NIR photometry with patchy ground footprints\cite{Mellier2025Euclid}; and live Vera C.\ Rubin Observatory LSST alerts\cite{Ivezic2019,Moller2021Fink}, joined by CSST\cite{Gong2019,Zhan2021}, scale toward $10^6$--$10^7$ events nightly, burying neutron stars, lower-mass-gap black holes ($2.2$--$5\,M_\odot$)\cite{ElBadry2023}, superluminous supernovae (SLSN-I)\cite{GalYam2019}, tidal disruption events (TDEs)\cite{Gezari2021}, kilonovae\cite{Metzger2020}, microlensing\cite{Wyrzykowski2023}, and misclassified quasars.

Uncovering these requires unsupervised out-of-distribution (OOD) detection trained solely on normal objects\cite{Pruzhinskaya2019,Malanchev2021,Villar2021,Ishida2021,Lochner2021,Muthukrishna2022}, yet real streams break standard generative detectors. Passband dropout is ubiquitous ($55.5\%$ of \texttt{StarEmbed/ZTF\_40k} lack $i$\cite{Li2025StarEmbed}; $77.7\%$ of Euclid galaxies lack $u$; $99.84\%$ of 2026 Rubin alerts lack $\ge 1$ \texttt{ugrizy} filter): imputation collapses normalizing flows\cite{Dinh2017,Durkan2019,Nalisnick2019}, Monte Carlo marginalization is slow at million-alert scale, and masked diffusion\cite{Ho2020} or Transformer autoencoders\cite{He2022MAE} rely on reconstruction errors that miss subtle anomalies at high energy cost. Moreover, heteroscedastic faint errors and censored upper limits (missing not at random) drive uncalibrated false-alarm rates toward $100\%$.

Quantum many-body physics offers a strictly classical alternative: the continuous Matrix Product State (MPS) Born machine\cite{Schollwock2011,Stoudenmire2016,Han2018,Grant2018,Bradley2020,Wang2020TNAD,Araz2021}. Unlike variational quantum circuits\cite{Huang2021,Cerezo2025}, classical tensor networks run deterministically on CPUs, encode normalized non-negative densities $p(\mathbf{x})=|\langle\Phi(\mathbf{x})|\Psi\rangle|^2/\langle\Psi|\Psi\rangle$ in linear complexity, and expose reduced density matrices yielding exact entropies\cite{Eisert2010}, quantum mutual information $I_Q(i:j)$, and conditional posteriors (classical diagnostics, not physical entanglement). Here we formulate an orthonormal B-spline MPS with unified Positive Operator-Valued Measure (POVM) contraction across nearly 300 million real sources: (i) analytically unifying missing-band, faint-noise, and flux-limit inference while decomposing loud 1-body eruptors from quiet cross-band binaries; (ii) streaming all 1,788 Gaia DR4 \texttt{VariSummary} shards (296.7M clean stars) and unifying multi-modal screening and conditional UV/spectral vetting of eighteen candidate dark massive companions; and (iii) transferring without tuning to 2026 Rubin LSST alerts, Euclid DR1-Foundation photometry, and 106-coefficient XP spectra.

\section*{Results}

\subsection*{Unified POVM inference and cross-band anomaly decomposition}

\begin{figure*}[t]
  \centering
  \includegraphics[width=0.96\textwidth]{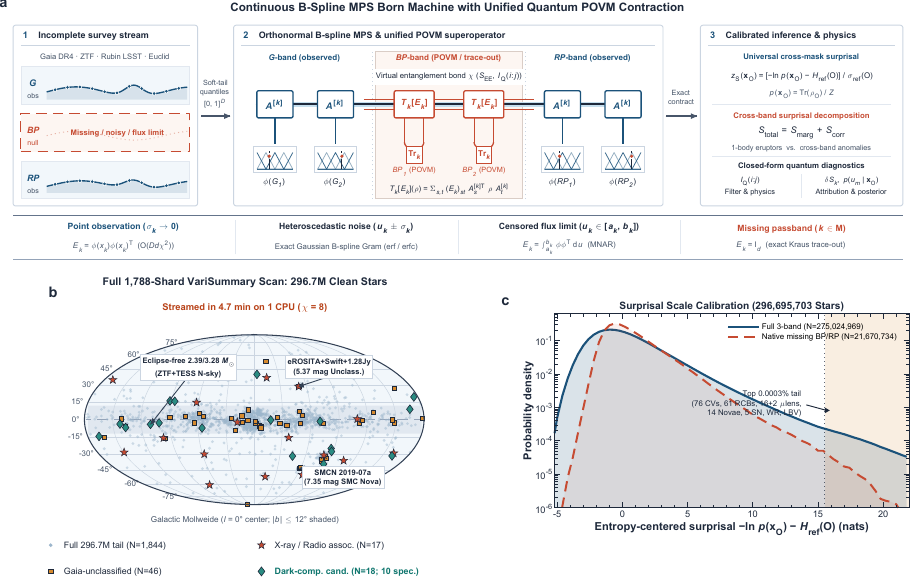}
  \caption{\textbf{Unified POVM tensor-network framework and full 1,788-shard ESA Gaia DR4 \texttt{VariSummary} scan.}
  \textbf{a}, Three-stage architecture of the classical continuous orthonormal B-spline MPS Born machine: incomplete multi-band streams are mapped onto $[0,1]^D$, contracted across virtual bond $\chi$ with parameter-free POVM operators $E_k$ covering point measurements, heteroscedastic noise, censored flux limits, and missing-passband Kraus trace-outs without imputation, and decomposed into standardized surprisal $z_{\mathcal{S}}(\mathbf{x}_{\mathcal{O}})$, 1-body versus beyond-marginal cross-band terms, and closed-form model diagnostics.
  \textbf{b}, All-sky Galactic Mollweide projection of the 296,695,703 clean ($N_G\ge 25$) stars streamed across all 1,788/1,788 official Gaia DR4 \texttt{VariSummary} shards ($|b|\le 12^\circ$ shaded), showing Top-tail anomalies ($N=1{,}844$, slate), Gaia-unclassified extreme discoveries ($N=46$, ochre squares), multi-mission X-ray/radio catalog associations ($N=17$ unique union, terracotta stars), multi-stage-audited candidate dark massive companions ($N=18$, including six northern LAMOST-vetted and four southern public GALAH-vetted systems, teal diamonds), and three spotlight recoveries: extragalactic SMC nova \texttt{SMCN 2019-07a}, radio/X-ray blazar \texttt{6167533970034510336}, and northern candidate \texttt{2009208966914852096} ($m_2=2.39/3.28\,M_\odot$ for $0.4\,M_\odot$/Gaia $M_1$).
  \textbf{c}, Entropy-centered surprisal densities across all 296,695,703 clean \texttt{VariSummary} stars, illustrating aligned score scales without collapse between full 3-band stars ($275{,}024{,}969$, navy) and natively missing-$BP/RP$ stars ($21{,}670{,}734$, dashed terracotta); quantitative FPR calibration is shown in Fig.~\ref{fig:6}b and Extended Data Fig.~4.}
  \label{fig:1}
\end{figure*}

We model the joint density of $D$ standardized features $\mathbf{x}\in[0,1]^D$ (variability, optical--NIR colors, or normalized spectral coefficients) as the Born-rule square of a continuous MPS wavefunction $|\Psi\rangle$ with rank-3 tensors $\{A^{[k]}\}_{k=1}^D$, physical dimension $d=10$, and bond dimension $\chi$ (Fig.~\ref{fig:1}a). Embedding each soft-tail-scaled feature into a Gram--Schmidt whitened linear B-spline basis $\boldsymbol{\phi}(u)$ ($\int_0^1 \boldsymbol{\phi}(u)\boldsymbol{\phi}(u)^\top\,\mathrm{d}u=\mathbf{I}_d$, $\phi_0\equiv 1$; Methods) avoids tail oscillations while enforcing $p(\mathbf{x})\ge 0$ and $\rho\succeq 0$.

Because $\boldsymbol{\phi}(u)$ is piecewise linear and orthonormal, all four measurement regimes unify into one parameter-free POVM superoperator contracted along the virtual bond:
\begin{equation}
p(E_1,\dots,E_D) = \frac{1}{Z}\,\mathrm{Tr}\!\left(\mathcal{T}_D[E_D] \circ \cdots \circ \mathcal{T}_1[E_1](\rho_0)\right),
\qquad
\mathcal{T}_k[E_k](\rho) = \sum_{s,t=0}^{d-1} (E_k)_{st}\, A^{[k]\top}_s \rho A^{[k]}_t,
\label{eq:povm}
\end{equation}
where each positive semidefinite $d\times d$ operator $E_k$ encodes observation physics: (i) point detections ($\sigma_k\to 0$), $E_k=\boldsymbol{\phi}(x_k)\boldsymbol{\phi}(x_k)^\top$ ($\mathcal{O}(Dd\chi^2)$); (ii) heteroscedastic faint errors ($\hat{u}_k\pm\sigma_k$), $E_k=\int_0^1 \mathcal{N}_{\mathrm{trunc}}(u;\hat{u}_k,\sigma_k^2)\,\boldsymbol{\phi}(u)\boldsymbol{\phi}(u)^\top\,\mathrm{d}u$, via closed-form \texttt{erf}/\texttt{erfc}/\texttt{exp} B-spline integrals (Methods); (iii) censored flux limits ($u_k\in[a_k,b_k]$), $E_k=\int_{a_k}^{b_k}\boldsymbol{\phi}(u)\boldsymbol{\phi}(u)^\top\,\mathrm{d}u$ (exact to $1.4\times 10^{-14}$); and (iv) missing passbands ($k\in\mathcal{M}$), $E_k=\mathbf{I}_d$, reducing identically to the completely positive trace-preserving Kraus channel $\mathcal{E}_k(\rho)=\sum_s A^{[k]\top}_s\rho A^{[k]}_s$. Standardizing marginal surprisal against normal-validation mean $H_{\mathrm{ref}}(\mathcal{O})$ and dispersion $\sigma_{\mathrm{ref}}(\mathcal{O})$ per mask $\mathcal{O}$ yields $z_{\mathcal{S}}(\mathbf{x}_{\mathcal{O}})=[-\ln p(\mathbf{x}_{\mathcal{O}})-H_{\mathrm{ref}}(\mathcal{O})]/\sigma_{\mathrm{ref}}(\mathcal{O})$, placing arbitrary masks on one false-positive threshold (Fig.~\ref{fig:1}c).

\begin{figure*}[t]
  \centering
  \includegraphics[width=\textwidth]{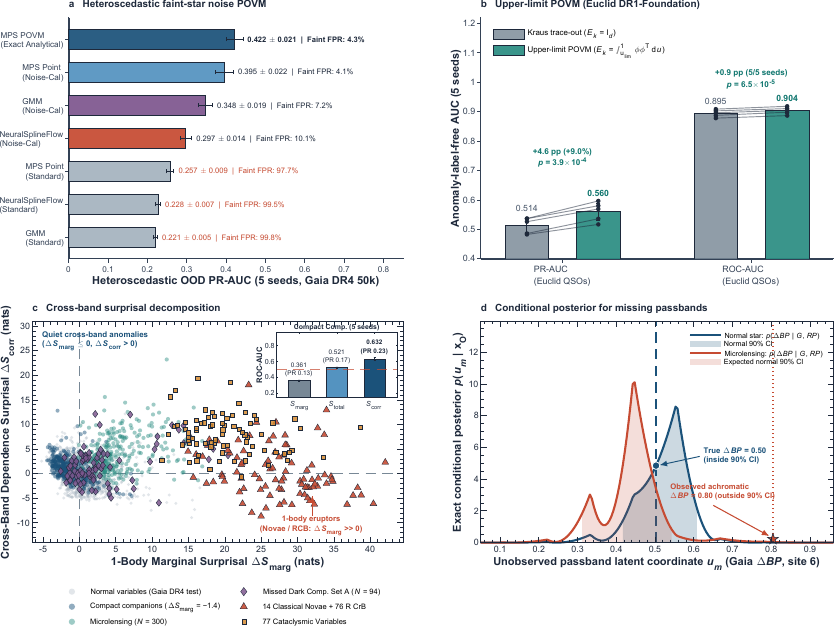}
  \caption{\textbf{Semi-synthetic POVM stress tests on real sources, cross-band surprisal decomposition, and exact conditional posteriors.}
  \textbf{a}, Five-seed independently retrained heteroscedastic faint-star injected-noise stress test on Gaia DR4 50k (50\% faint sources, $\sigma\sim\mathrm{Uniform}[0.10,0.22]$), showing analytical \texttt{MPS\_POVM} achieving \#1 PR-AUC ($0.422\pm 0.021$, mean $\pm$ s.d.) and stable $4.3\%$ faint FPR versus noise-calibrated and uncalibrated ($97.7\%$--$99.8\%$ FPR) baselines.
  \textbf{b}, Five-seed paired gains on real ESA Euclid DR1-Foundation sources under simulated ground-band ($g,r$) flux-limit censoring, where upper-limit POVMs outperform missing-at-random trace-outs on all seeds ($+9.0\%$ PR-AUC, paired $p=3.9\times 10^{-4}$).
  \textbf{c}, Unstandardized 2D surprisal decomposition ($\Delta\mathcal{S}_{\mathrm{marg}}$ vs.\ $\Delta\mathcal{S}_{\mathrm{corr}}$ in nats relative to normal medians), contrasting loud 1-body eruptors (14 classical novae + 76 R~CrB stars and 77 CVs from the full-archive tail) against quiet cross-band-anomalous binaries (\texttt{COMPACT\_COMPANION}, $\Delta\mathcal{S}_{\mathrm{marg}}=-1.39$\,nats; inset shows canonical five-seed ROC/PR-AUC lifting from one-sided $0.361$, two-sided $|\Delta\mathcal{S}_{\mathrm{marg}}|$ $0.508$, and $\mathcal{S}_{\mathrm{total}}$ $0.521$ to $\mathcal{S}_{\mathrm{corr}}$ $0.632\pm 0.016$, paired $p=1.4\times 10^{-4}$).
  \textbf{d}, Exact closed-form conditional posterior $p(\Delta BP\mid G,RP)$ on held-out Gaia DR4 missing-$BP$ stars ($94.4\%$ conservative empirical 90\% CI coverage, $-52\%$ RMSE vs.\ unconditional prior) contrasting a normal variable against an achromatic microlensing event violating its predicted chromatic envelope.}
  \label{fig:2}
\end{figure*}

Semi-synthetic stress tests validate all four regimes without per-mask retraining (Fig.~\ref{fig:2}, Extended Data Table~3). Under a five-seed Gaia DR4 faint-star noise test (50\% faint, $\sigma\sim\mathrm{Uniform}[0.10,0.22]$; Fig.~\ref{fig:2}a), \texttt{MPS\_POVM} achieves \#1 PR-AUC ($0.422\pm 0.021$), ROC-AUC ($0.665\pm 0.016$), and Purity@100 ($85.2\%$) at $4.3\%$ faint FPR (bright $4.5\%$), beating noise-calibrated point MPS ($0.395$, $p=2.6\times 10^{-5}$), \texttt{GMM} ($0.348$, $p=0.0020$), and \texttt{NeuralSplineFlow} ($0.297$, $p=1.3\times 10^{-4}$), while uncalibrated models hit $97.7\%$--$99.8\%$ faint FPR. Under simulated $g,r$ censoring on Euclid DR1-Foundation ($u_k\ge 0.65$; Fig.~\ref{fig:2}b), upper-limit POVMs lift QSO PR-AUC by $+9.0\%$ ($0.514\to 0.560$, $p=3.9\times 10^{-4}$) and ROC-AUC from $0.895$ to $0.904$ ($p=6.5\times 10^{-5}$).

Single-site reduced density matrices $\rho_k$ algebraically decompose total surprisal into 1-body marginal extremity and beyond-marginal cross-band dependence (negative pointwise total correlation):
\begin{equation}
\mathcal{S}_{\mathrm{total}}(\mathbf{x}_{\mathcal{O}}) = \underbrace{\sum_{k\in\mathcal{O}} \left[-\ln \boldsymbol{\phi}(x_k)^\top \rho_k \boldsymbol{\phi}(x_k)\right]}_{\mathcal{S}_{\mathrm{marg}}(\mathbf{x}_{\mathcal{O}})\;\text{(1-body extremity)}} \;+\; \underbrace{\left(-\ln \frac{p(\mathbf{x}_{\mathcal{O}})}{\prod_{k\in\mathcal{O}} p_k(x_k)}\right)}_{\mathcal{S}_{\mathrm{corr}}(\mathbf{x}_{\mathcal{O}})\;\text{(cross-band dependence)}}.
\label{eq:decomp}
\end{equation}
In the unstandardized $(\Delta\mathcal{S}_{\mathrm{marg}},\Delta\mathcal{S}_{\mathrm{corr}})$ plane (nats relative to normal medians; Fig.~\ref{fig:2}c), two distinct regimes emerge: loud 1-body eruptors---14 classical novae ($\Delta\mathcal{S}_{\mathrm{marg}}=+31.6$\,nats) and 76 R~Coronae Borealis (R~CrB) stars---stretch horizontally, whereas quiet \texttt{COMPACT\_COMPANION} binaries ($N=2{,}000$) are \emph{quieter} than normal stars in single bands ($\Delta\mathcal{S}_{\mathrm{marg}}=-1.39$\,nats) yet emerge via cross-band inconsistency ($\Delta\mathcal{S}_{\mathrm{corr}}=+0.86$\,nats). Across canonical five-seed splits ($N=2{,}000$), $\mathcal{S}_{\mathrm{corr}}$ reaches ROC $0.632\pm 0.016$ / PR $0.232\pm 0.014$, beating one-sided $\mathcal{S}_{\mathrm{marg}}$ ($0.361$ / $0.129$), two-sided $|\Delta\mathcal{S}_{\mathrm{marg}}|$ ($0.508\pm 0.004$ / $0.167$; $+12.4$\,pp ROC / $+39\%$ PR, paired $p_{\mathrm{ROC}}=1.4\times 10^{-4}$, $p_{\mathrm{PR}}=7.4\times 10^{-4}$, seed-42 bootstrap 95\% CI $\Delta\mathrm{ROC}=[+0.110,+0.144]$), and $\mathcal{S}_{\mathrm{total}}$ ($0.521$ / $0.168$; Extended Data Table~3), while combining both lifts PR over 1-body tails by $+87\%$ on missed dark companions and $+31\%$ on microlensing. Closing environments around unobserved site $m$ gives exact conditional posteriors $p(u_m\mid\mathbf{x}_{\mathcal{O}})=\boldsymbol{\phi}(u_m)^\top\rho_{m\mid\mathcal{O}}\boldsymbol{\phi}(u_m)$ (Fig.~\ref{fig:2}d), reaching conservative 90\% coverage of $94.4\%$ on Gaia missing-$BP$ ($-52\%$ RMSE vs.\ prior) and $89.1\%$ on Euclid missing-$u$ while exposing achromatic microlensing.

Across twelve classical, parameter-free (\texttt{ECOD}\cite{Li2023ECOD}, \texttt{COPOD}\cite{Li2020COPOD}), and deep baselines (\texttt{NeuralSplineFlow}\cite{Durkan2019}, \texttt{TabDiff}\cite{Ho2020}, \texttt{TabMAE}\cite{He2022MAE}), \texttt{MPS} ($\chi=16$, ExactCal) yields the strongest accuracy--efficiency trade-off (Extended Data Figs.~1--2, 4--6; Extended Data Table~1; Supplementary Table~1). On \texttt{StarEmbed/ZTF\_40k} ($55.5\%$ missing $i$), MPS leads PR-AUC ($0.525\pm 0.006$, $p\le 0.0067$; $p_{\mathrm{boot}}<10^{-3}$) and Purity@100 ($89.0\%$, $7.7\times$ enrichment); ablating coupling ($\chi=1$) drops PR-AUC by $-0.176$. On Gaia DR4 50k dropout, MPS leads every metric (PR-AUC $0.649\pm 0.005$, Purity@100 $98.6\%$, microlensing ROC $0.968$), holds across $0\%$--$100\%$ missing-$BP/RP$ ($r=0.9997$ vs.\ 32,768-sample MC; $4.96\%$--$5.15\%$ FPR vs.\ $100\%$ for imputed flows), and runs in $0.85$--$0.98$\,s/$10^6$ on one M1 Pro CPU ($8.2$--$153\times$ faster/greener than deep models) and $0.033$--$0.040$\,s/$10^6$ ($7.63$--$11.03$\,J/$10^6$) on one NVIDIA L20 GPU ($14.5$--$608\times$ lower energy, scaling linearly to $D=110$ under $<1$\,GB VRAM; Extended Data Fig.~6).

\subsection*{Full 1,788-shard Gaia DR4 \texttt{VariSummary} scan and multi-wavelength zoology}

Leveraging this linear-complexity POVM contraction, streaming all 1,788 Gaia DR4 \texttt{VariSummary} shards (296,695,703 clean stars, $N_G\ge 25$, from $>403$\,M raw rows; 21,670,734 missing-$BP/RP$) takes 282.9\,s (4.71\,min for $\chi=8$, $14.3$\,J/$10^6$, $<1.5$\,GB RAM; projected 9.9\,s / $2.26$\,kJ L20 compute) with aligned cross-mask scales (Fig.~\ref{fig:1}b,c). Within the Top-1,000 joint tail ($0.00034\%$; $0/1{,}000$ Model~A/B overlap, Methods), $49.9\%$ pass six astrometric quality flags despite zero astrometric inputs. In a uniform 48/48-tile 1,008,000-star audit (Extended Data Fig.~5a), MPS's Top-250 reaches $71.6\%$ cleanliness versus $37.6\%$ (\texttt{GMM\_ExactCal}) and $34.8\%$ (\texttt{IsolationForest}), delivering $2.3\times$ more clean exotics ($34$ vs.\ $15$), $5.0\times$ more unclassified extremes ($15$ vs.\ $3$), and $2.5\times$ weaker brightness bias ($\rho=+0.100$ vs.\ $+0.254$).

\begin{figure*}[t]
  \centering
  \includegraphics[width=\textwidth]{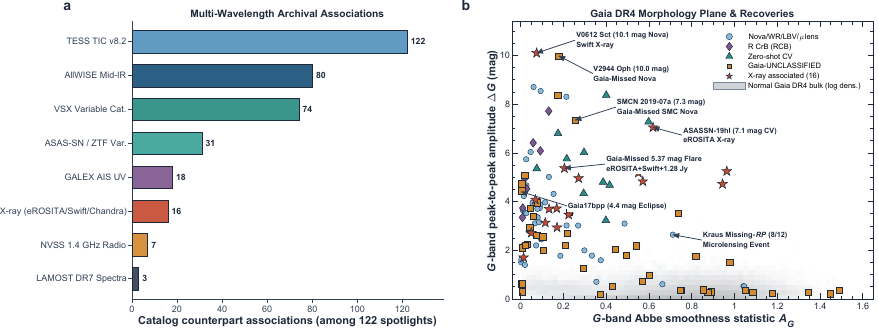}
  \caption{\textbf{Multi-wavelength archival associations across the full 296.7-million and 1-million Gaia DR4 blind scans.}
  \textbf{a}, Error-circle-vetted archival catalog associations among the 122 unique cleanest spotlight targets combined from all 1,788 Gaia DR4 \texttt{VariSummary} shards (296.7M clean stars; 78 spotlights, 11 core catalogs) and the uniform 1M scan (45; 13 catalogs), including 16 unique X-ray (eROSITA/Swift/Chandra) and 7 NVSS radio ($\le 1.4''$) associations, 18 GALEX UV detections, and 3 LAMOST DR7 spectra (TESS TIC provides cross-catalog coverage rather than independent confirmation); inset summarizes the Top-1,000 Joint ($0.00034\%$ tail) class breakdown.
  \textbf{b}, Optical variability morphology plane ($\Delta G$ vs.\ Abbe smoothness $\mathcal{A}_G$; smaller $\mathcal{A}_G$ indicates smoother coherent trends) overlaid on 40,000 normal Gaia DR4 background stars (gray density), highlighting anomaly-label-free recoveries of \texttt{V0612 Sct}, Gaia-unclassified \texttt{V2944 Oph} and extragalactic \texttt{SMCN 2019-07a}, X-ray CVs, \texttt{Gaia17bpp}, and natively missing-$RP$ Kraus-marginalized microlensing event \texttt{4055670994116293376} ($n_{\mathrm{obs}}=8/12$).}
  \label{fig:3}
\end{figure*}

From optical variability alone, the Top-1,000 recovers 61 Gaia-classified R~CrB candidates (76 wider), 76 CVs (77 wider), 14 classical novae (plus 76 \texttt{S}-type eruptors led by \texttt{V0612 Sct}, $\Delta G=10.11$\,mag), 16 microlensing events (18 with Missing-Band, including \texttt{Gaia19bld} and missing-$RP$ \texttt{4055670994116293376}, $n_{\mathrm{obs}}=8/12$), 16 Be/$\gamma$~Cas stars, 13 symbiotics, 5 supernovae, \texttt{WR 76}, LBV \texttt{V0432 Car}, \texttt{Gaia17bpp}, and 18 NSS binaries (Fig.~\ref{fig:3}a,b). Cross-matching the 122 cleanest spotlights across up to 13 catalogs (Supplementary Tables~2--3) finds 16 X-ray (eROSITA, Swift, Chandra) and 7 NVSS radio associations ($\le 1.40''$), plus \texttt{UNCLASSIFIED} transients: SMC nova \texttt{SMCN 2019-07a} (\texttt{4685624636344633728}, $\Delta G=7.35$\,mag), \texttt{V2944 Oph} ($9.99$\,mag), radio/X-ray blazar \texttt{6167533970034510336} ($1.28$\,Jy), polar \texttt{3646450942524067072}, changing-look quasar \texttt{SDSS J1113+5313} (\texttt{842443236519461504}, $z=0.239$\cite{MacLeod2019,Graham2020,Green2022}), and uncataloged bursts \texttt{170329679884731008}, \texttt{5600451403391956480} ($W1{-}W2=+0.94$), and \texttt{5870122744876118400} (Extended Data Table~2).

\subsection*{Multi-modal MPS screening, likelihood-ratio refinement, and vetting of candidate dark companions}

\begin{figure*}[t]
  \centering
  \includegraphics[width=\textwidth]{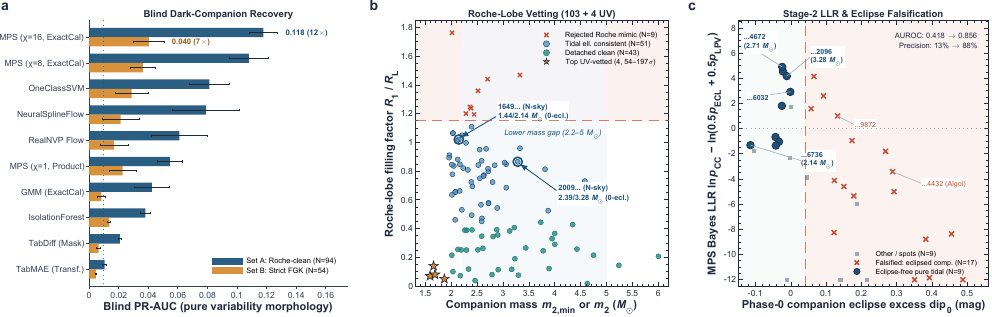}
  \caption{\textbf{Retrospective anomaly-label-free recovery, Stage-2 MPS likelihood-ratio refinement, and multi-stage falsification of preselected Gaia DR4 candidate dark companions.}
  \textbf{a}, Five-seed variability-only PR-AUC (mean $\pm$ s.d.) on preselected, physically vetted missed dark-companion candidates (Set~A $N=94$, navy; Set~B $N=54$, ochre) trained purely on normal stars with zero orbital, RV, or color inputs; MPS beats \texttt{GMM} by $2.8$--$5.0\times$ and \texttt{TabMAE} by $8.0$--$11.8\times$.
  \textbf{b}, Roche-lobe filling factor $R_1/R_L$ versus companion mass ($m_{2,\min}$ for SB1s assuming Gaia $M_1$, $m_2$ for \texttt{AstroSpectroSB1}) across all 103 preselected variable systems plus our four high-confidence UV/RVS-vetted \texttt{AstroSpectroSB1} systems, separating 9 purged Roche-overfill mimics ($R_1/R_L>1.15$) from detached and ellipsoidal binaries and highlighting eclipse-free northern candidates \texttt{2009208966914852096} ($m_2=2.39/3.28\,M_\odot$) and \texttt{164926263130116736} ($1.44/2.14\,M_\odot$).
  \textbf{c}, Stage-2 equal-weight MPS log-likelihood ratio $\ln p_{\mathrm{CC}}-\ln(\tfrac{1}{2}p_{\mathrm{ECL}}+\tfrac{1}{2}p_{\mathrm{LPV}})$ versus Gaia DR4 RV superior-conjunction companion eclipse excess $\mathrm{dip}_0$ across the 35 missed cool-giant subset ($T_{\mathrm{eff}}<5{,}000$\,K, $\log g<2.6$ of the 67 variable SB1s), separating eclipse-free tidal candidates ($\mathrm{dip}_0\lesssim 0$, AUROC $0.418$ single-class $\to 0.856$ LLR, $0.876$ under 33\% missing bands) from 17 falsified luminous Algol eclipsers (terracotta crosses).}
  \label{fig:4}
\end{figure*}

Whereas the blind scan's outer tail is dominated by loud 1-body eruptors, our cross-band decomposition (Eq.~(\ref{eq:decomp}), Fig.~\ref{fig:2}c) predicts that MPS should preferentially elevate quiet tidal binaries missed by Gaia's dedicated pipeline\cite{Gomel2023,Chornay2026}. To test retrospective anomaly-label-free recovery, we preselected all 103 clean variable Gaia DR4 NSS binaries with $m_{2,\mathrm{lower}}>1.5\,M_\odot$ omitted from \texttt{vari\_compact\_companion}, purged 9 Roche-overfilling mimics ($R_1/R_L>1.15$), and evaluated variability-only re-ranking on \textbf{Set A} ($N=94$, $0.99\%$ base rate) and \textbf{Set B} ($N=54$ cool FGK primaries, $T_{\mathrm{eff}}\le 7{,}200$\,K, $0.57\%$) using only the 12 variability features (zero orbital, RV, parallax, or color inputs). Across five seeds, MPS ($\chi=16$, ExactCal) wins decisively across the physically vetted Roche-lobe sample (Fig.~\ref{fig:4}a,b, Extended Data Table~1, Supplementary Table~4): on Set~A, MPS reaches PR-AUC $0.118\pm 0.010$ ($12.0\times$ random; Rec@1\%FPR $15.5\%$, $\chi=8$: $16.6\%$), beating \texttt{GMM} by $2.8\times$ ($p=0.0014$, seed-42 bootstrap $\Delta\mathrm{PR}=+0.087$, $p_{\mathrm{boot}}<10^{-3}$), \texttt{ECOD}/\texttt{COPOD} by $2.3$--$6.6\times$, and \texttt{TabMAE} by $11.8\times$ ($p<10^{-4}$). \texttt{TabMAE} scores \emph{below chance} (ROC $0.476$ Set~A; $0.413$ Set~B) because smooth tides reconstruct more easily than noisy stars ($0.74$--$0.89\times$ error). MPS holds \#1 margins on Set~B ($5.0\times$ above \texttt{GMM}, $p=0.0069$) and magnitude-matched controls ($G\in[11.96,14.71]$: Set~A $0.294$ vs.\ $0.108$--$0.228$; Extended Data Fig.~5b).

Because single-class surprisal ($-\ln p_{\mathrm{normal}}$) still ranks high-amplitude stripped-giant eclipsers ($\Delta G=0.35$--$0.86$\,mag) above gentle ellipsoidal tides ($\Delta G=0.08$--$0.28$\,mag; AUROC $=0.418$), we pair Stage-1 screening with a Stage-2 equal-weight class-conditional MPS log-likelihood ratio $\mathrm{LLR}_{\mathrm{MPS}}(\mathbf{x}_{\mathcal{O}})=\ln p_{\mathrm{CC}}(\mathbf{x}_{\mathcal{O}})-\ln[\tfrac{1}{2}p_{\mathrm{ECL}}(\mathbf{x}_{\mathcal{O}})+\tfrac{1}{2}p_{\mathrm{LPV}}(\mathbf{x}_{\mathcal{O}})]$ that preserves exact Kraus missing-band marginalization (Methods; Fig.~\ref{fig:4}c). On the held-out 35-star cool-giant subset ($T_{\mathrm{eff}}<5{,}000$\,K, $\log g<2.6$ of 67 variable SB1s with $m_2(M_1{=}0.4\,M_\odot)\ge 1.4\,M_\odot$), $\mathrm{LLR}_{\mathrm{MPS}}$ lifts AUROC from $0.418$ to $0.856$ (PR $0.406\to 0.773$) and retains $0.876$ ($0.856$ vs.\ $0.816$ \texttt{GMM} PR; all-cool-giant $0.798$ vs.\ $0.692$) under 33\% dropout, while Morris cuts\cite{Morris1985} lift precision from $13.4\%$ to $77.8\%$ ($87.5\%$ after RV folding). Folding Gaia DR4 $G/BP/RP$, raw TESS \texttt{SAP\_FLUX}, and 6.75--7.57\,yr ZTF curves onto RV superior conjunction ($\phi=0$) falsifies 26 eclipsed mimics (17/35 cool giants; Methods), leaving five unreported eclipse-free cool-giant ellipsoidal candidates led by northern target \texttt{2009208966914852096} ($43.75$\,d, $m_2=2.39/3.28\,M_\odot$, $R_1/R_L=0.87$, ZTF $A_2/A_1=31.4\times$) and \texttt{164926263130116736} ($53.77$\,d, $1.44/2.14\,M_\odot$, 99.6th MPS percentile; Extended Data Table~2).

\begin{figure*}[t]
  \centering
  \includegraphics[width=\textwidth]{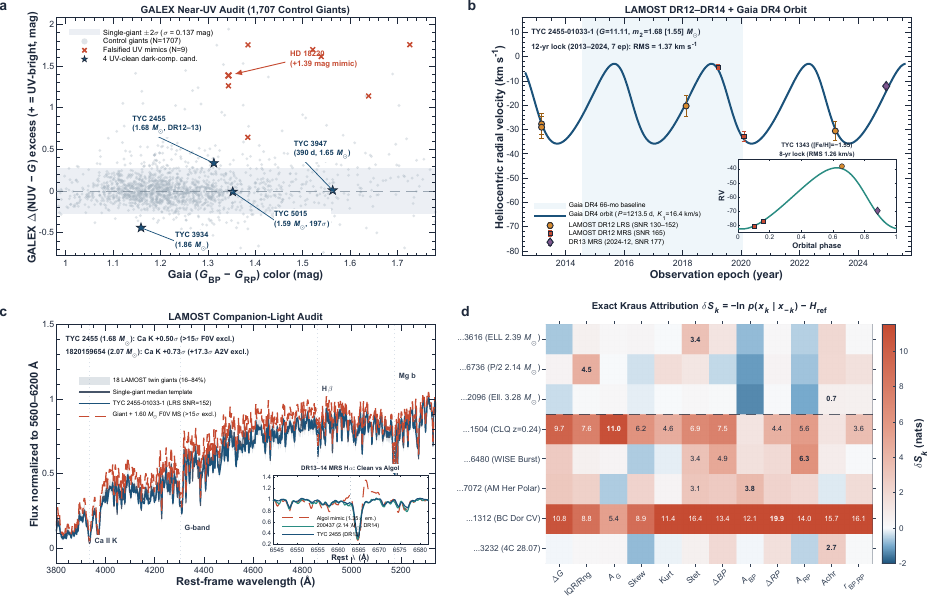}
  \caption{\textbf{Empirical ultraviolet auditing, LAMOST DR12--DR14 spectroscopic vetting of candidate dark massive companions, and closed-form Kraus attribution.}
  \textbf{a}, Empirical GALEX near-UV excess $\Delta(\mathrm{NUV}-G)$ versus $(G_{\mathrm{BP}}-G_{\mathrm{RP}})$ across 1,707 matched single control giants ($\sigma=0.137$\,mag, $\pm 2\sigma$ shaded), consistent with zero UV excess for our four top UV-vetted candidates (navy stars; \texttt{TYC 3934-00312-1} lies on a GALEX field edge) while exposing falsified UV-bright mimics led by \texttt{HD 18220} ($+1.39$\,mag).
  \textbf{b}, Twelve-year LAMOST DR12--DR13 LRS/MRS radial velocities (2013--2024, seven epochs including new Dec 2024 DR13 MRS at $\mathrm{SNR}=177$, plum diamond) tracking the Gaia DR4 Keplerian orbit of \texttt{TYC 2455-01033-1} ($P=1{,}213.5$\,d, $m_2=1.68\,[1.55]\,M_\odot$) to $1.37\,\mathrm{km\,s^{-1}}$ RMS; inset shows the 8-yr DR12--DR14 orbit lock ($1.26\,\mathrm{km\,s^{-1}}$ RMS, including Dec 2025 DR14 MRS) of metal-poor halo giant \texttt{TYC 1343-02576-1} ($[\mathrm{Fe/H}]=-1.55$, $m_2=1.48/1.95\,M_\odot$).
  \textbf{c}, High-SNR LAMOST blue-optical LRS spectrum ($3{,}800$--$5{,}340$\,\AA, $\mathrm{SNR}_g=152$) of \texttt{TYC 2455-01033-1} matching 18 single-star twin giants ($>15\sigma$ Ca\,\textsc{ii}~K exclusion of a $1.60\,M_\odot$ F0V companion; summary box notes $+17.3\sigma$ A2V exclusion on $2.07\,M_\odot$ \texttt{1820159654887120256} and $\mathrm{SNR}_g=378$ DR13 \texttt{TYC 4738-00571-1}); inset contrasts quiescent DR13--DR14 MRS ($R=7{,}500$) H$\alpha$ absorption in \texttt{TYC 2455-01033-1} and $2.14\,M_\odot$ \texttt{2004376132288163072} against the falsified $1.35\times$ H$\alpha$-emitting Algol mimic \texttt{3405045919037370496}.
  \textbf{d}, Perturbation-free Kraus conditional model attribution $\delta\mathcal{S}_k(\mathbf{x})$ across all 12 variability features (colorbar capped at $11$\,nats; exact values annotated inside cells; full Gaia DR4 IDs in Extended Data Table~2 and Supplementary Table~3).}
  \label{fig:5}
\end{figure*}

Wide detached orbits ($P\gtrsim 300$\,d) exhibit negligible tides, so Gaia DR4 \texttt{AstroSpectroSB1} astrometry defines the initial pool while the same continuous B-spline MPS architecture and POVM inference protocol, independently trained on each feature manifold, handles multi-modal companion-light vetting via Eq.~(\ref{eq:povm}) conditional posteriors and densities (Methods). Across 614 bright ($G\le 13.5$) orbits, Gaia photocenter dilution ($\mathtt{fluxratio}\le 0.025$, $1\sigma$ upper $\le 0.06$) removes $80.5\%$ of luminous companions, and empirical GALEX near-UV calibration against 1,707 single giants ($\sigma=0.137$\,mag; Fig.~\ref{fig:5}a) exposes $+1.39$\,mag excess in hidden-companion mimic \texttt{HD 18220} (removing $61.5\%$ of low-dust mimics). Evaluated on this 5-D UV--optical manifold without tuning, exact MPS conditional posteriors $p(\mathrm{NUV}-G\mid\mathbf{x}_{\mathcal{O}})$ natively trace out missing $[\mathrm{M/H}]$ in 10/32 binaries via Kraus contraction ($95.2\pm 1.2\%$ 90\% coverage), separating UV-excess mimics at $\mathrm{AUROC}=0.834\pm 0.036$ ($\mathrm{PR}=0.727\pm 0.076$, $p=0.0027$, beating joint \texttt{GMM} $0.660$ and \texttt{IsolationForest} $0.543$) and isolating four bright detached candidates led by \texttt{TYC 5015-00637-1} ($G=9.01$, $197\sigma$, $1.59\,M_\odot$) and 390-d \texttt{TYC 3947-02558-1} ($1.65\,M_\odot$; Extended Data Table~2). For dusty low-latitude binaries lacking UV coverage, an identically configured MPS trained on nine extinction-independent optical absorption depths across 254 single LAMOST giants separates reddened A/F mimics at $\mathrm{AUROC}=0.866\pm 0.029$ ($\mathrm{PR}=0.717\pm 0.052$), using leave-one-site-out Kraus attribution to pinpoint diluted lines while placing clean candidates inside the single-giant bulk ($-1.16\sigma$ to $-0.19\sigma$, and $-0.02\sigma$ for positive control \texttt{4551067644586648704}).

Independent dual-hemisphere optical spectroscopy across 272 all-sky zero-dilution Gaia DR4 orbits ($\mathtt{fluxratio}\le 0.03$, $1\sigma$ upper $\le 0.08$, $m_{2,\mathrm{lower}}\ge 1.35\,M_\odot$; 119 northern $\delta\ge 0^\circ$, 153 southern $\delta<0^\circ$) corroborates this MPS vetting while falsifying reddened A/F companions, H$\alpha$-emitting Algols, and TESS triples (Methods). In the north, LAMOST DR12--DR14 spectroscopy vets six candidates ($1.46$--$2.14\,M_\odot$; Fig.~\ref{fig:5}b,c), led by 12-yr RV-locked \texttt{TYC 2455-01033-1} ($>15\sigma$ F0V exclusion), metal-poor halo giant \texttt{TYC 1343-02576-1} ($[\mathrm{Fe/H}]=-1.55$), and two $>2\,M_\odot$ systems (\texttt{1820159654887120256}, \texttt{2004376132288163072}). In the south, public 3.9-m GALAH DR4 ($R=28{,}000$; Gaia~BH2 positive control) plus a 175-giant SkyMapper DR4 $u/v$ locus ($\sigma=0.056/0.047$\,mag) vets four further single-lined candidates ($1.41$--$1.55\,M_\odot$, CCD1 $0.973$--$0.986$, secondary CCF $\le+0.29\%$, zero $u/v$ excess $\le+1.2\sigma$; Supplementary Fig.~1, Supplementary Table~5). Together, these yield eighteen previously unreported candidate dark massive companions (Extended Data Table~2; compact equal-mass inner binaries or double white dwarfs remain possible pending high-resolution follow-up; Methods). Closing the loop back to the tensor network, perturbation-free Kraus conditional attribution $\delta\mathcal{S}_k(\mathbf{x})$ (Fig.~\ref{fig:5}d) explicitly decomposes the variability features driving each anomaly, linking Stage-1 MPS discovery directly to physical follow-up.

\subsection*{Cross-survey generalization across 2026 Rubin LSST, Euclid DR1-Foundation, and 106-coefficient XP spectra}

\begin{figure*}[t]
  \centering
  \includegraphics[width=\textwidth]{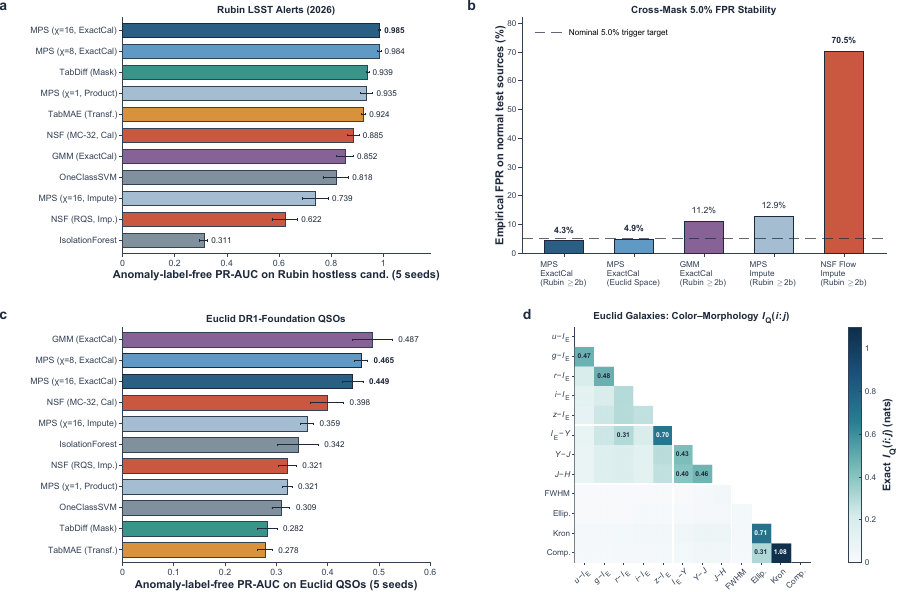}
  \caption{\textbf{Cross-survey generalization across live 2026 Vera C.\ Rubin LSST alerts and ESA Euclid DR1-Foundation photometry.}
  \textbf{a}, Five-seed anomaly-label-free PR-AUC (mean $\pm$ s.d.) on the labeled 2026 Rubin LSST hostless--SN benchmark ($N=547$ hostless positives vs.\ $921$ held-out normal SNe per seed, $37.3\%$ positives, drawn from 25,144 Fink alerts with $99.84\%$ missing $\ge 1$ \texttt{ugrizy} filter); exact Kraus MPS ($\chi=16$: $0.985\pm 0.004$) beats all nine non-MPS and ablated baselines ($p\le 0.0097$) in $0.156$\,s on one CPU (and ranks \#1 at $0.673\pm 0.025$ after stripping SNR and peak contrast; Supplementary Table~6).
  \textbf{b}, Universal $5.0\%$ cross-mask FPR stability (seed 42: threshold calibrated on 1-band validation SNe, evaluated on $\ge 2$-band Rubin test SNe; and Euclid DR1-Foundation space-only tiles dropping all five ground bands), contrasting calibrated MPS ($4.3\%$ and $4.9\%$) against the $70.5\%$ collapse of imputed \texttt{NeuralSplineFlow}. Inset summarizes five-seed labeled-benchmark precision/recall ($547+921$, $37.3\%$ positives) at nominal $0.1\%$ validation FPR ($0.39\%$ empirical test FPR) alongside its projected $\approx 81\%$ full-stream precision at the observed $2.2\%$ hostless prevalence (Supplementary Table~6).
  \textbf{c}, Five-seed anomaly-label-free PR-AUC recovering $1{,}477$ unobscured quasars from $32{,}847$ extended galaxies ($34{,}324$ primary benchmark out of $47{,}898$ valid NISP-spectroscopic sources; Methods) in ESA Euclid DR1-Foundation under heterogeneous ground-footprint dropout; MPS ($\chi=8$, \#1 ROC-AUC $0.905$) beats all deep and imputation baselines ($p\le 0.0092$), while \texttt{GMM} attains higher mean PR-AUC ($0.487$) with $3.2\times$ larger variance.
  \textbf{d}, Lower-triangular $12\times 12$ reduced-state mutual information matrix $I_Q(i:j)$ (diagonal omitted) learned unsupervised from Euclid DR1-Foundation galaxies, exposing the optical--NIR bridge ($0.70$\,nats), weakest redward $u$-band coupling ($0.47$\,nats to $g$, $\le 0.20$\,nats redward), and strong intra-block VIS morphology coupling ($\mathrm{Kron}\leftrightarrow\mathrm{Comp}=1.08$\,nats) decoupled from colors.}
  \label{fig:6}
\end{figure*}

Applying this identical anomaly-label-free MPS protocol ($\chi=8$ or $16$, $d=10$) without tuning across distinct survey modalities transfers cleanly to live 2026 Rubin LSST alerts, Euclid DR1-Foundation photometry, and 106-coefficient Gaia DR4 XP spectra (Fig.~\ref{fig:6}, Extended Data Fig.~6c,d, Extended Data Table~4).

On 25,144 live 2025--2026 Rubin alerts from Fink\cite{Moller2021Fink} ($99.84\%$ missing $\ge 1$ \texttt{ugrizy} filter; 24,964 \texttt{griz}-active scored in $0.156$\,s on one CPU), trained on 3,681 normal SNe ($D=12$), hostless candidates ($N=547$) separate by peak SNR ($\mathrm{ROC}=0.991$), so the 12-D task tests missing-band robustness: imputed \texttt{NeuralSplineFlow} ($0.622$) and \texttt{MPS} ($0.739$) collapse and inflate 1-to-multiband FPR to $70.5\%$, whereas Kraus \texttt{MPS} ($\chi=16$) leads full ($0.985\pm 0.004$, $p\le 0.0097$; Fig.~\ref{fig:6}a) and 1:1 mask-matched controls ($N=546$/seed; PR $0.993\pm 0.004$, $p\le 0.0071$) while holding $4.3\%$ cross-mask FPR (Fig.~\ref{fig:6}b). On the enriched labeled benchmark ($547$ hostless vs.\ $921$ normal SNe; $37.3\%$ positives), nominal $0.1\%/1\%/5\%$ validation FPR thresholds give empirical test FPRs of $0.39\%/1.13\%/6.23\%$ (benchmark precision/recall $99.2\%/75.5\%$, $98.1\%/93.1\%$, $90.5\%/99.5\%$, Purity@250 $99.8\%$), projecting $\approx 81\%/65\%/26\%$ full-stream precision at $2.2\%$ prevalence (Supplementary Table~6). Stripping SNR and peak contrast to pure 4-band variability removes the single-feature shortcut ($\mathrm{PR}=0.097$), yet Kraus MPS still leads ($\mathrm{PR}=0.673\pm 0.025$ vs.\ \texttt{GMM\_ExactCal} $0.607\pm 0.073$, imputed MPS $0.422$, $p=1.1\times 10^{-4}$, \texttt{IsolationForest} $0.342$; Purity@100 $81.2\%$). Blind scans recover live TNS transients: \texttt{SN 2026amom} (\texttt{Ia-91T}, $z=0.089$, $0.14\%$ FPR), $z=0.936$ \texttt{SN 2026uid} (\texttt{SLSN-I}, $3.3\%$ FPR in $r,i$), \texttt{AT 2026aorr} ($0.27\%$), and \texttt{LINEAR 21291582} ($0.14\%$).

Among 47,898 valid Euclid DR1-Foundation NISP sources\cite{Mellier2025Euclid} (12 color/VIS features, $77.7\%$ missing $u$), $34{,}324$ form the primary benchmark ($32{,}847$ extended galaxies vs.\ $1{,}477$ point-like QSOs; the remaining $13{,}574$ are $6{,}441$ extended QSOs, $3{,}149$ compact galaxies, and $3{,}984$ stars; Methods). Under heterogeneous ground dropout (1/3 native, 1/3 missing $u,g,r$, 1/3 space-only), 12-D \texttt{MPS} ($\chi=8$) achieves \#1 ROC-AUC ($0.905\pm 0.005$) and beats all deep/imputation baselines in PR ($0.465\pm 0.012$, $p\le 0.0092$), while \texttt{GMM} attains higher mean PR ($0.487\pm 0.039$) with $3.2\times$ larger variance (Fig.~\ref{fig:6}c, Extended Data Table~4) at $4.91\%$ space-only FPR. Matched-protocol ablation (Supplementary Table~6) confirms 4-D VIS morphology drives primary separation (MPS ROC $0.939$ vs.\ $0.910$ hetero / $0.866$ native 12-D joint), whereas 8-D color-only MPS ($0.641/0.553$) trails \texttt{GMM} ($0.704/0.711$), so Euclid mainly tests mixed-feature dropout stability. On the $6{,}441$ \emph{extended} QSOs (\texttt{point\_like\_prob} $<0.5$), compactness ($\mathrm{ROC}=0.405$) and ellipticity ($0.481$) fall below chance while MPS maintains $\mathrm{ROC}=0.623$ ($\mathrm{PR}=0.567$). Out-of-fold \texttt{galaxy}-catalog scans recover misclassified Gaia QSOs ($0.003''$--$0.033''$)---missing-$u$ $z=1.80$ QSO \texttt{-550900262412809185}, \texttt{WDJ0413-4340}\cite{GentileFusillo2021} (\texttt{-634307093436723355}), and extended $z=1.03$ AGN \texttt{2335673230767328321} ($\Delta\mathcal{S}_{\mathrm{marg}}=-1.51$, $\Delta\mathcal{S}_{\mathrm{corr}}=+3.68$\,nats). Across 62,836 Gaia DR4 106-coefficient XP spectra (Extended Data Fig.~6c,d), MPS ($\chi=16$) leads full ROC ($0.756\pm 0.012$) and PR ($0.198\pm 0.008$, $p\le 0.033$), keeps \#1 ROC ($0.724\pm 0.013$, $+3.5$\,pp over imputed MPS, $p=0.0011$) under 50\% missing RP spectra, and isolates \texttt{WDJ0316+0445} ($18.1$\,kK) and hot-subdwarf candidate \texttt{LB 2844} (\texttt{1306361548360576}).

Finally, exact two-site reduced-state mutual information $I_Q(i:j)=S(\rho_i)+S(\rho_j)-S(\rho_{ij})$ (Fig.~\ref{fig:6}d, Extended Data Fig.~3) reveals Euclid's optical--NIR bridge ($0.70$\,nats), weak redward $u$-band coupling ($\le 0.20$\,nats beyond $g$ at $0.47$\,nats), and VIS coupling ($\mathrm{Kron}\leftrightarrow\mathrm{Comp}=1.08$\,nats); distinguishes Gaia eclipsers, giants, RR~Lyrae, and QSOs; and quantifies LSST/PLAsTiCC\cite{Kessler2019,MMU2024} filter trade-offs across 25 subsets---\texttt{ugr} maximizes blue TDE/SLSN-I ROC ($0.711$ vs.\ $0.667$ for \texttt{gri}), while \texttt{gri} protects red kilonovae ($0.576$ vs.\ $0.511$ for \texttt{uz}).

\section*{Discussion}

Our results unify multi-survey anomaly discovery around exact POVM contraction on a compact MPS Born machine (6,560--25,920 parameters for $D=12, d=10, \chi=8$--$16$), resolving structured incompleteness while separating loud 1-body eruptors from quiet cross-band-anomalous binaries without quantum hardware or GPU clusters. MPS beats 149k-parameter flows, masked diffusion, and masked Transformers---most strikingly on dark companions ($1.5$--$11.8\times$ PR-AUC)---because orthonormal B-splines capture multi-modal cross-band correlations without flow density inversion\cite{Nalisnick2019} or autoencoder blind spots on smooth tides, while one POVM superoperator eliminates imputation shift. Practically, analytical \texttt{GMM} suffices on low-dimensional near-Gaussian static loci (5-D UV or 8-D colors), whereas non-Gaussian variability, 106-coefficient spectra, severe dropout/noise/censoring, million-alert throughput, and cross-band diagnostics favor MPS.

Sharing linear-complexity marginalization with probabilistic circuits and Einsum networks\cite{Peharz2020EiNet}, three Born-rule properties go beyond sum-product networks: signed amplitudes permit interference while enforcing $p(\mathbf{x})\ge 0$ (strictly more expressive than non-negative tensor trains and HMMs at matched rank\cite{Glasser2019Expressive}); positive semidefinite reduced density matrices yield exact $S_{\mathrm{EE}}$, $I_Q(i:j)$, and 1-body versus cross-band decomposition; and all four measurement regimes reduce to parameter-free $d\times d$ POVM contractions.

Four boundaries frame our scope. First, inference is strictly classical (no quantum speedup claimed), though $\chi$-bond states map to isometric circuits\cite{Schon2005,Schollwock2011}; Kraus contraction scales linearly to 106-coefficient spectra ($<1$\,GB VRAM), while raw 2D images warrant tree tensor networks. Second, uniform linear knots ($d=10$) compress $>10\sigma$ eruptors into the outermost cell, remediable via tail-refined knots. Third, although Stage-2 LLR, multi-stage vetting, northern LAMOST DR12--DR14, and public southern $R=28{,}000$ GALAH DR4 plus 350/384\,nm SkyMapper photometry disfavor single main-sequence companions, Roche mimics, Algols, reddened A/F stars, and H$\alpha$ mass-transfer binaries, our 18 candidates derive from preselected Gaia DR4 orbits without completeness/FDR injection-recovery modeling, and single-lined orbits cannot yet exclude compact equal-mass inner binaries or double white dwarfs\cite{ElBadry2023}; northern blue/high-resolution spectroscopy will further test \texttt{2009208966914852096}, \texttt{TYC 5015-00637-1}, and eccentric \texttt{TYC 0758-01659-1} ($f(M)=1.18\,M_\odot$). Fourth, streaming 296.7M clean \texttt{VariSummary} stars in 4.7\,min on one CPU ($\chi=8$; projected 9.9\,s L20 compute) positions MPS as a frugal Stage-1 triage engine for nightly $10^6$--$10^7$ Rubin and CSST alerts.

\section*{Methods}

\subsection*{Multi-survey real and simulated datasets}
All experiments enforce strict zero-leakage unsupervised protocols (scalers, density models, and entropy references fit solely on normal training/validation splits; Supplementary Note~1):
\begin{enumerate}
  \item \textbf{Real on-sky \texttt{StarEmbed/ZTF\_40k}} ($N=42{,}585$ variable stars)\cite{Li2025StarEmbed}: 12 multi-band ZTF $g,r,i$ variability features with native $55.5\%$ missing $i$-band coverage ($29{,}047/4{,}150/8{,}301$ normal train/val/test vs.\ $1{,}087$ rare variable anomalies).
  \item \textbf{All-sky ESA Gaia DR4 50k} ($N=51{,}733$ sources)\cite{Chornay2026,Gavras2026}: Uniform across 12/12 HEALPix Level-0 tiles via ESA Gaia DR4 TAP. We extract 12 strictly sky- and extinction-independent morphology features (excluding mean magnitudes and static colors): six $G$-band features ($\ln(1+\Delta G)$, $\mathrm{IQR}_G/(\Delta G+0.01)$, $\mathcal{A}_G$, signed-$\ln(1+|\mathrm{skew}_G|)$, signed-$\ln(1+|\mathrm{kurt}_G|)$, signed-$\ln(1+|\mathrm{Stetson}_G|)$), two $BP$-band ($\ln(1+\Delta BP)$, $\mathcal{A}_{BP}$), two $RP$-band ($\ln(1+\Delta RP)$, $\mathcal{A}_{RP}$), and two cross-band coupling terms ($\ln[(\Delta BP+0.05)/(\Delta RP+0.05)]$, Pearson $r_{BP,RP}$). Normal variables (\texttt{ECL}, \texttt{RR}, \texttt{LPV}, \texttt{AGN}, \texttt{YSO}; $47{,}190$) train the manifold evaluated against \texttt{MICROLENSING} ($1{,}343$), \texttt{COMPACT\_COMPANION} ($2{,}000$), and \texttt{FLARE} ($1{,}200$).
  \item \textbf{Full 1,788-shard \texttt{VariSummary} and 1M uniform ESA Gaia DR4 blind scans}: Sample flow: all 1,788/1,788 official Gaia DR4 \texttt{VariSummary} Parquet shards (Dec 2026 release; $>402.99\times 10^6$ raw rows, excluding non-variable/low-cadence Gaia sources) $\to$ 296,695,703 clean stars with $N_G\ge 25$ (retaining all 21,670,734 natively missing-$BP/RP$ stars) streamed via HTTP Range reads ($21.09$\,GB zstd Parquet). A disjoint 40,000-star all-sky training set and 10,000-star validation set (50,000 total) build Model~A ($\chi=8$ and $\chi=16$), leaving 296,645,703 stars strictly held-out from Model~A streamed in $<1.5$\,GB RAM. An auxiliary normal-variable specialist Model~B ($\chi=16$, trained on the 47,190 normal variables of the Gaia DR4 50k benchmark, 80/20 train/val) is median/IQR-standardized alongside Model~A on the 10k validation set and combined as $0.5\,z_A+0.5\,z_B$ solely for stars with $\Delta G\ge 0.20$\,mag to rank the Top-1,000 joint tail and Top-500 bright ($G\le 15$) variable track, merged with Model~A's Top-500 all-sky and Top-500 missing-band tracks into the 1,844-star anomaly pool. Post-hoc union auditing of the archived Dec 2026 scan confirmed $0/1{,}000$ overlap between Model~B's 47,190 normal stars and the Top-1,000 joint tail, $0/500$ in the missing-band and bright tracks, and $0/122$ in the curated spotlights (1 overlapping YSO appeared only in Model~A's all-sky track, excluded from Model~A; verifiable in \texttt{nc\_model\_b\_overlap\_audit.json}); for future runs, the released \texttt{scan\_full\_gaia\_dr4.py} enforces Model~A$\cup$B union exclusion by default (with \texttt{--model-a-holdout-only} reproducing the archived 296,645,703 count). A separate uniform 48/48-tile sample ($1{,}008{,}000$ stars; 960,000 held-out) provides the head-to-head yield comparison against \texttt{GMM\_ExactCal} and \texttt{IsolationForest}.
  \item \textbf{Pipeline-missed Gaia DR4 candidate dark massive companions}: Extracted from \texttt{gaiadr4.nss\_masses} $\bowtie$ \texttt{nss\_two\_body\_orbit} $\bowtie$ \texttt{vari\_summary} $\bowtie$ \texttt{gaia\_source} with $m_{2,\mathrm{lower}}>1.5\,M_\odot$, \texttt{significance} $\ge 12$, \texttt{goodness\_of\_fit} $<5$, clean IPD/blending, and explicit absence from \texttt{vari\_compact\_companion} ($N=103$ initial variable systems $\to 94$ Roche-consistent $\to 67$ variable SB1s audited for eclipses $\to 35$ cool giants [$T_{\mathrm{eff}}<5{,}000$\,K, $\log g<2.6$] for Stage-2 LLR, plus 614 bright $G\le 13.5$ clean \texttt{AstroSpectroSB1} orbits for detached-orbit vetting).
  \item \textbf{Simulated LSST/CSST 5-band transients} ($N=7{,}848$)\cite{Kessler2019,MMU2024}: Multimodal Universe PLAsTiCC ($u,g,r,i,z$ peak flux and duration plus photo-$z$, $D=11$ wavelength-ordered sites), trained on normal SNe and evaluated without anomaly labels on KN, SLSN-I, and TDEs across all 25 filter subsets.
  \item \textbf{Live 2026 Vera C.\ Rubin Observatory LSST alerts} ($N=25{,}144$ real \texttt{DiaObject}s)\cite{Ivezic2019,Moller2021Fink}: Retrieved via Fink public Rubin API ($99.84\%$ natively missing $\ge 1$ \texttt{ugrizy} band; 24,964 have $\ge 1$ \texttt{griz} band scored for throughput while 180 are $u/y$-only). Across $b\in\{g,r,i,z\}$ ($D=12$), we extract three cadence-free photometric features per band (signed $\ln(1+|\mathrm{SNR}_{\mathrm{mean},b}|)$, $\ln(1+|\Delta f_{\mathrm{psf},b}|/(|f_{\mathrm{sci},b}|+100))$, and peak-to-science contrast), masking bands whenever $N_{\mathrm{data},b}=0$. Normal SNe ($3{,}681$) train the model tested on hostless transient candidates ($547$), a strict 1:1 mask-matched control ($N=546$/seed; one hostless mask lacks a normal-SN match; mask-only ROC $=0.500$), and a 4-band pure variability-amplitude ablation stripping both SNR and peak contrast (Supplementary Table~6).
  \item \textbf{ESA Euclid DR1-Foundation optical+NIR catalog} ($N=47{,}898$ valid NISP-spectroscopic sources from 48,000 raw rows; Nov 2026 release)\cite{Mellier2025Euclid}: Retrieved from ESA Euclid TAP across northern and southern footprints. We construct $D=12$ brightness-invariant features: five ground colors ($u,g,r,i,z-I_E$, native $77.7\%$ missing $u$), three space colors ($I_E{-}Y_E$, $Y_E{-}J_E$, $J_E{-}H_E$), and four VIS morphology metrics ($\log_{10}\mathrm{FWHM}$, ellipticity, $\log_{10}R_{\mathrm{Kron}}$, compactness). Complete sample accounting across all 47,898 valid sources: $32{,}847$ extended galaxies (\texttt{point\_like\_prob} $<0.5$; normal training/test pool) and $1{,}477$ point-like unobscured quasars (\texttt{point\_like\_prob} $\ge 0.5$; OOD test set) form the $34{,}324$-source primary benchmark; the remaining $13{,}574$ comprise $6{,}441$ extended/host-resolved quasars (evaluated separately), $3{,}149$ compact galaxies (excluded from normal training to avoid point-source contamination), and $3{,}984$ stars (excluded from galaxy-vs-QSO scoring). Because VIS morphology correlates with \texttt{point\_like\_prob}, we also evaluate 8-D color-only and 4-D morphology-only ablations (Supplementary Table~6).
  \item \textbf{ESA Gaia DR4 106-coefficient continuous BP+RP XP spectra} ($N=76{,}016$ downloaded; $N=62{,}836$ cleanly labeled benchmark sources): Six official archive \texttt{XpContinuousMeanSpectrum} shards joined with \texttt{GaiaSource}. The 51 BP and 55 RP Hermite coefficients ($D=106$) are independently $L_2$-normalized per band for brightness invariance and zero cross-band leakage when RP is dropped; excluding 13,180 sources without clean class labels leaves 60,813 clean single stars training five-seed models evaluated against 2,023 anomalies: quasars ($1{,}166$), galaxies ($724$), and white dwarfs ($133$). A separate synthetic GPU scaling test (Extended Data Fig.~6b) sweeps symmetric dimensions up to $D=110$ ($55+55$).
\end{enumerate}

\subsection*{Soft-tail scaling, orthonormal B-spline MPS, and unified analytical POVMs}
Observed normal training features are mapped onto $[0,1]^D$ via a \texttt{SoftTailQuantileScaler}: Gaussian quantile mapping $z_j$ extended linearly beyond $[1\%,99\%]$ via IQR and compressed smoothly by $u_j=\sigma(z_j/\tau)$ ($\tau=1.6$). Each $u\in[0,1]$ embeds into a $d=10$ orthonormal continuous basis constructed from uniform linear B-spline hat functions $\{B_m(u)\}_{m=0}^{d-1}$, replacing $B_0$ with $\sum_m B_m(u)\equiv 1$ and applying Cholesky whitening $W=L^{-1}C$ to the tridiagonal Gram matrix so $\phi_0(u)\equiv 1$ and $\int_0^1 \boldsymbol{\phi}(u)\boldsymbol{\phi}(u)^\top\,\mathrm{d}u=\mathbf{I}_d$ to $<10^{-14}$. Initializing $A^{[k]}_{0,0,0}=1$ with small perturbations enforces uniform initialization ($\log p=0$) without barren plateaus. Exact marginal negative log-likelihood $-\frac{1}{B}\sum_n \ln p(\mathbf{x}^{(n)}_{\mathcal{O}_n})$ is minimized via AdamW with early stopping on normal validation loss. Features with natural spectral ordering are arranged by wavelength ($G\to BP\to RP$, $u\to g\to r\to i\to z$, or 106-D $BP\to RP$ coefficients) to align local correlations with the 1D area law (Extended Data Fig.~5d); for unordered tabular surveys, site order can be initialized automatically from the maximum spanning tree of empirical pairwise mutual information.

For any heteroscedastic site $k$ carrying $\mathcal{N}_{\mathrm{trunc}}(u;\hat{u}_k,\sigma_k^2)$ on $[0,1]$, each linear hat $B_j(u)$ is affine on every uniform knot cell $[t_j,t_{j+1}]$ ($h=1/(d-1)$). Cell-standardized coordinates $z_0=(t_j-\hat{u}_k)/\sigma_k$, $z_1=(t_{j+1}-\hat{u}_k)/\sigma_k$ yield exact raw Gaussian moments $I_0=\Phi(z_1)-\Phi(z_0)$ (using \texttt{erfc} in the tails), $I_1=\varphi(z_0)-\varphi(z_1)$, and $I_2=I_0+z_0\varphi(z_0)-z_1\varphi(z_1)$, assembling the exact tridiagonal Gram matrix $G_{\mathrm{raw}}$ analytically without quadrature or Monte Carlo sampling, transforming to $E_k=W(G_{\mathrm{raw}}/Z_{\mathrm{trunc}})W^\top$ (matching 32k MC at $\sigma=0.08$ to $r=0.9995$ and exact Kraus trace-out as $\sigma\to\infty$ to $1.28\times 10^{-9}$). Because $\boldsymbol{\phi}(u)\boldsymbol{\phi}(u)^\top$ is quadratic per cell, censored intervals $E_k([a_k,b_k])=\int_{a_k}^{b_k}\boldsymbol{\phi}(u)\boldsymbol{\phi}(u)^\top\,\mathrm{d}u$ integrate to machine precision ($1.42\times 10^{-14}$) via knot-aligned 2-point Gauss--Legendre quadrature. Under joint observed sites $\mathcal{O}$ and censored sites $\mathcal{C}$, subtracting $H_{\mathrm{ref}}(\mathcal{O})$ isolates the calibrated continuous surprisal on $\mathcal{O}$ plus the dimensionless non-detection surprisal $-\ln P(u_{\mathcal{C}}\in[a,b]\mid\mathbf{x}_{\mathcal{O}})\ge 0$.

Exact conditional posteriors $p(u_m\mid\mathbf{x}_{\mathcal{O}})=\boldsymbol{\phi}(u_m)^\top\rho_{m\mid\mathcal{O}}\boldsymbol{\phi}(u_m)$ follow by contracting left ($1\to m-1$) and right ($D\to m+1$) virtual-bond environments via Eq.~(\ref{eq:povm}) around site $m$ and trace-normalizing. Exact single-site ($\rho_i$) and two-site ($\rho_{ij}$) reduced density matrices are obtained by precomputing double-precision left/right environments, opening physical indices at site $i$, propagating through intermediate sites via exact trace-out Kraus channels $\mathcal{E}_k$, and closing at site $j$, giving $I_Q(i:j)=S(\rho_i)+S(\rho_j)-S(\rho_{ij})\ge 0$ (verified to $2.2\times 10^{-16}$ at $\chi=1$).

\subsection*{Stage-2 MPS likelihood ratio and multi-stage dark-companion falsification audit}
To separate subtle tidal dark companions from luminous eclipsing mimics while preserving exact missing-band marginalization, we train three separate class-conditional B-spline MPS models ($\chi=8$, identical 12 morphology features) exclusively on Gaia DR4's officially cataloged \texttt{COMPACT\_COMPANION} ($N=2{,}000$), \texttt{ECL} ($N=11{,}991$), and \texttt{LPV} ($N=11{,}765$) samples from our 50k benchmark, and evaluate the exact equal-weight log-likelihood ratio $\mathrm{LLR}_{\mathrm{MPS}}(\mathbf{x}_{\mathcal{O}})=\ln p_{\mathrm{CC}}(\mathbf{x}_{\mathcal{O}})-\ln[\tfrac{1}{2}p_{\mathrm{ECL}}(\mathbf{x}_{\mathcal{O}})+\tfrac{1}{2}p_{\mathrm{LPV}}(\mathbf{x}_{\mathcal{O}})]$ strictly out-of-sample on all 67 Roche-consistent missed variable SB1s ($m_2(M_1{=}0.4\,M_\odot)\ge 1.4\,M_\odot$, $\Delta G\ge 0.03$\,mag). Every surviving system undergoes a five-stage physical falsification audit:
\begin{enumerate}
  \item \textbf{Roche-lobe and Morris tidal ceiling:} Independent recomputation of $f(M)$, $m_{2,\min}$ (for both Gaia nominal $M_1$ and a stripped-giant $0.4\,M_\odot$ lower bound), extinction-corrected $R_1$\cite{Andrae2018}, Eggleton periastron $R_1/R_L$\cite{Eggleton1983}, and Morris ellipsoidal amplitude limits\cite{Morris1985} ($\Delta G\le 0.35$\,mag, $\mathrm{IQR}/\mathrm{Range}\ge 0.40$, $\mathrm{kurt}\le -0.3$).
  \item \textbf{RV superior-conjunction eclipse audit:} Folding Gaia DR4 visit-by-visit $G/BP/RP$ photometry, raw per-sector TESS \texttt{SAP\_FLUX} (jointly fitting per-sector zero-point offsets rather than QLP \texttt{KSPSAP} detrending, which suppresses $P>27$\,d tides), and 6.75--7.57\,yr IRSA ZTF DR $g,r$ light curves onto the exact RV superior-conjunction phase $\phi=0$ (giant in front, companion hidden) to test for any companion eclipse excess $\mathrm{dip}_0$, chromaticity shift $\Delta(BP{-}RP)_0$, or phase drift between orbit halves. Independently, two northern survivors (\texttt{2009208966914852096} and \texttt{447047241583012736}) appear in AAVSO VSX / ZTF periodic-variable catalogs as semi-regular variables with periods of $21.910$\,d and $29.713$\,d---matching $P_{\mathrm{orb}}/2$ to $0.16\%$--$0.17\%$ and corroborating their ellipsoidal double-wave morphology once phase-locked to the Gaia DR4 orbits.
  \item \textbf{Astrometric--RV photocenter dilution:} Across 614 bright ($G\le 13.5$) \texttt{AstroSpectroSB1} orbits, requiring $\mathtt{fluxratio}\le 0.025$ and Gaia $1\sigma$ bound $\mathtt{fluxratio\_upper}\le 0.06$ for the top UV subsample ($\le 0.03$, $\le 0.08$ across the 272-orbit spectroscopic pool) excludes bright luminous companions ($\sim 0.04$--$0.05$\,mas parallax zero-point uncertainty shifts inferred light by $1$--$3\%$, leaving equal-mass K-dwarf pairs allowed). For MRS-only $2.14\,[1.92]\,M_\odot$ system \texttt{2004376132288163072} ($M_G=+0.68$, lacking 3,933\,\AA\ LRS coverage), a $2.14\,M_\odot$ A2V main-sequence companion ($M_G\approx +1.10$) predicts $F_2/F_1\approx 0.40$--$0.68$ ($\mathtt{fluxratio}\approx 0.29$--$0.40$ accounting for $A_G=0$--$0.6$\,mag) versus observed $+0.027\pm 0.049$ ($>5\sigma$ rejection), complementing its sharp Mg\,b and quiescent H$\alpha$ across six DR13--DR14 MRS epochs.
  \item \textbf{Empirical GALEX near-UV single-giant locus:} Fitting $(\mathrm{NUV}-G)$ versus $(BP{-}RP)$, extinction $E(B{-}V)$, and metallicity $[\mathrm{Fe/H}]$ across 1,707 matched single Gaia DR4 control giants ($\sigma=0.137$\,mag), retaining \texttt{HD 18220} ($+1.39$\,mag) as a positive UV-mimic control to flag hidden F/G main-sequence companions and hierarchical triples.
  \item \textbf{Gaia DR4 RVS spectral line dilution and coordinate/alias deduplication:} Measuring median absorption-line depth ratios across Gaia DR4 \texttt{MEAN\_SPECTRUM\_RVS} spectra relative to 42 matched local single twin giants (leave-one-out single-star baseline $+1.0\pm 4.2\%$), paired with coordinate-based ($<1''$) and multi-alias expansion (Gaia DR4, TIC, TYC, HIP, 2MASS) across Gaia DR3 NSS, \texttt{bh\_two\_body\_orbit}, OpenAlex, arXiv, and Skydex.
\end{enumerate}

\subsection*{LAMOST DR12--DR14 optical spectroscopic vetting and mimic falsification}
Cross-matching all 938 northern ($\delta\ge -10^\circ$) clean Gaia DR4 orbits against public LAMOST DR12 v2.0 (291 stars; 298 LRS, 488 MRS epochs) and authorized LAMOST DR13 v1.0 / DR14 v0 (adding 44 stars and 192 2024--2026 epochs through June 2026), we downloaded coadded LRS ($3{,}700$--$9{,}097$\,\AA) and MRS ($R=7{,}500$; $4{,}950$--$5{,}350$\,\AA, $6{,}300$--$6{,}800$\,\AA) FITS spectra, verified Keplerian RV phase lock (allowing one constant zero-point offset; precise LAMOST RV applications require plate- and fibre-level zero-point checks), and measured extinction-independent absorption depths (Ca\,\textsc{ii}~K core/wings, G-band, H$\delta$, H$\gamma$, H$\beta$, Mg\,b, H$\alpha$) against 12--18 matched LAMOST twin giants ($\Delta T_{\mathrm{eff}}\le 75$\,K, $\Delta\log g\le 0.22$, $\Delta[\mathrm{Fe/H}]\le 0.15$) via median/MAD scatter. As a positive control, this recovered known Gaia DR3 NS candidate \texttt{4551067644586648704} ($+10.1\sigma$ Ca\,\textsc{ii}~K) while falsifying hidden mimics missed by photocenter cuts: reddened A/F companions (\texttt{425754408638966656}, $E(B{-}V)=0.52$, G-band $-7.36\sigma$, H$\gamma$ $+5.89\sigma$, H$\delta$ $+5.06\sigma$; \texttt{3370664224799960960}, Ca\,\textsc{ii}~K $-13.4\sigma$; \texttt{3103816154353276416}, $-17.9\sigma$), H$\alpha$-emitting Algols (\texttt{3405045919037370496}, $1.24$--$1.35\times$, $9.67\%$ RMS), spurious SB1s (\texttt{440950243448389760}, $27.1\,\mathrm{km\,s^{-1}}$ RMS), and TESS triples (\texttt{496963214058078720}/\texttt{TIC 280883908}). Six unreported systems passed all tests (Extended Data Table~2; alongside bright $G=9.31$, $2.15\,M_\odot$ \texttt{TYC 0709-00757-1}/\texttt{3340706106353944576}, Ca\,\textsc{ii}~K $+0.09\sigma$, and eccentric \texttt{TYC 0758-01659-1}/\texttt{3355861839052660864}, $e=0.461$, $f(M)=1.18\,M_\odot$, quiescent DR13 MRS). For \texttt{1820159654887120256}, the nominal companion mass $m_2=2.07\,[1.96\text{--}2.18]\,M_\odot$ is conditional on Gaia DR4 $M_1=1.91\,M_\odot$ (scaling down to $1.39\,M_\odot$ at $M_1=0.8\,M_\odot$), and while single-epoch LAMOST DR12 LRS excludes a single $2.07\,M_\odot$ A2V star at $+17.3\sigma$ in Ca\,\textsc{ii}~K, an equal-mass $2\times 1.04\,M_\odot$ G-dwarf inner binary ($1.7\%$ $G$-band light, $+1.4\sigma$ Ca\,\textsc{ii}~K) or double white dwarf cannot yet be excluded.

To verify that the same continuous B-spline MPS architecture and POVM inference protocol, independently trained on each feature manifold, unifies detached-orbit vetting alongside variability discovery, we ran two zero-leakage five-seed benchmarks (seeds 42--46; identical \texttt{SoftTailQuantileScaler}, $\chi=8, d=10$). First, on the 5-D UV manifold ($G_{\mathrm{BP}}{-}G_{\mathrm{RP}}$, $M_G$, $E(B{-}V)$, $[\mathrm{M/H}]$, $\mathrm{NUV}-G$; 1,360/347 train/val control giants), conditional posteriors $p(u_{\mathrm{NUV}-G}\mid\mathbf{x}_{\mathcal{O}})$ natively trace out missing $[\mathrm{M/H}]$ in 10/32 binaries ($95.2\pm 1.2\%$ 90\% coverage); the UV-bright $z$-score separates 10 mimics ($\Delta\mathrm{NUV}>0.55$\,mag) from 22 clean companions ($\Delta\mathrm{NUV}\le 0.35$\,mag, $|\mathtt{fluxratio}|\le 0.025$) at $\mathrm{AUROC}=0.834\pm 0.036$, $\mathrm{PR}=0.727\pm 0.076$ ($p=0.0027$), beating joint \texttt{GMM} ($0.660\pm 0.018$, $p=0.0012$) and \texttt{IsolationForest} ($0.543\pm 0.013$, $p=3.5\times 10^{-5}$), while conditional \texttt{GMM} reaches $0.940\pm 0.008$ on this near-Gaussian locus. Second, on the 9-D LAMOST spectral-line manifold (Ca\,\textsc{ii}~K core/wing, Ca\,\textsc{ii}~H, G-band, H$\delta$, H$\gamma$, H$\beta$, Mg\,b, H$\alpha$) across 254 single giants (205/49 train/val), anomaly-label-free MPS separates 5 dust-obscured A/F mimics from 14 clean companions at $\mathrm{AUROC}=0.866\pm 0.029$, $\mathrm{PR}=0.717\pm 0.052$ (vs.\ \texttt{IsolationForest} $0.823\pm 0.036$, \texttt{GMM} $0.911\pm 0.025$), with leave-one-site-out Kraus attribution flagging the diluted line while placing \texttt{TYC 4738-00571-1}, \texttt{TYC 2455-01033-1}, and \texttt{TYC 1343-02576-1} ($-1.16\sigma$ to $-0.19\sigma$) alongside positive control \texttt{4551067644586648704} ($-0.02\sigma$) inside the single-giant bulk.

\subsection*{Public southern GALAH DR4 ($R=28{,}000$) and SkyMapper DR4 ($u/v$) vetting}
From our full 1,882-orbit clean Gaia DR4 dark-companion catalog (938 at $\delta\ge -10^\circ$; 944 at $\delta<-10^\circ$), we selected all 272 all-sky zero-dilution orbits ($\mathtt{fluxratio}\le 0.03$, $1\sigma$ upper $\le 0.08$, $m_{2,\mathrm{lower}}\ge 1.35\,M_\odot$: 119 northern $\delta\ge 0^\circ$, 153 southern $\delta<0^\circ$; 136/136 at $\delta=-10^\circ$) and cross-matched public GALAH DR4 ($R=28{,}000$ 3.9-m AAT/HERMES)\cite{Buder2025GALAH}. Eleven zero-dilution orbits (15 spectra, all $\delta<0^\circ$) matched, all single-lined (\texttt{rv\_comp\_nr} $=1$) and tracking Gaia DR4 RVs at J2017.5 to $|\Delta\mathrm{RV}|=0.01$--$0.97\,\mathrm{km\,s^{-1}}$; the wider 1,882-orbit catalog also recovered known black-hole binary Gaia~BH2 (\texttt{5870569352746779008}, $\mathtt{fluxratio\_upper}=0.084$) as a positive control. Restricting the 11 matches to evolved subgiant/lower-RGB primaries ($\log g\in[2.5,3.5]$, where $1.4$--$2.1\,M_\odot$ MS companions contribute $\ge 15$--$61\%$ contrast) with $P\le 1{,}500$\,d selected exactly five systems, excluding five upper-RGB/AGB giants ($\log g=0.51$--$2.31$, four with $P=1{,}530$--$2{,}997$\,d) and one dwarf (\texttt{6475655404885617920}, $\log g=4.47$, $P=46.1$\,d). Public 1D single-fit FITS spectra confirmed undiluted CCD1 ($4{,}715$--$4{,}895$\,\AA) \texttt{mob}-masked median observed/model ratios and negligible secondary CCF peaks ($20\le|\Delta v|\le 200\,\mathrm{km\,s^{-1}}$): $0.973$--$0.986$ and $\le +0.29\%$ for the four new candidates, and $0.963$ / $+0.35\%$ for the fifth verification target (vs.\ $0.977$ / $+0.87\%$ for Gaia~BH2), plus quiescent H$\alpha$ (core minima $0.133$--$0.253$), solar $[\mathrm{Ba/Fe}]=-0.07$ to $+0.07$, and Gaia \texttt{NON\_VARIABLE} / zero-GALEX stability. Calibrating an empirical SkyMapper DR4 near-UV locus ($u$ 350\,nm, $v$ 384\,nm)\cite{Onken2024SkyMapper} across 175 frozen single GALAH+SkyMapper control giants ($\sigma_{u-g}=0.056$, $\sigma_{v-g}=0.047$\,mag) places all five systems within $-1.75\sigma$ to $+1.18\sigma$ (22--63 local twins each; Supplementary Fig.~1, Supplementary Table~5). Coordinate and multi-alias deduplication confirmed four new candidates: \texttt{5286476512216959232} ($m_2=1.55/1.42\,M_\odot$ for Gaia/GALAH $M_1$, $\mathtt{fluxratio}=-0.014$ vs.\ $f_{\mathrm{1MS}}=0.156$), \texttt{6362128458495488512} ($1.51/1.61\,M_\odot$, retaining $1.38\,M_\odot$ at $M_1=0.8\,M_\odot$), \texttt{4677064873898524800}/\texttt{TYC 8880-00532-1} ($G=10.65$, $e=0.542$, $1.50/1.43\,M_\odot$; oscillating giant\cite{Beck2024}), and three-epoch \texttt{5478052665165275776} ($1.41/1.34\,M_\odot$, UMWD/NS border). The fifth, $2.13\,[2.27]\,M_\odot$ \texttt{5468674518174169984}, appeared contemporaneously\cite{Pieck2026} and is reported as an independent verification (excluding even a G0V+G0V inner binary expected at $+3.7$--$4.5\sigma$).

\subsection*{Baselines, dual-platform energy metering, multi-archive vetting, and statistics}
Modern PyTorch baselines (\texttt{NeuralSplineFlow}, 4 RQS coupling layers, 149k params; \texttt{TabDiff\_MaskNative}, 50-step masked diffusion, 43.5k params; \texttt{TabMAE\_Transformer}, 2-layer 4-head masked Transformer, 38.7k params) and classical/parameter-free baselines (\texttt{GMM\_ExactCal}, \texttt{OneClassSVM}, \texttt{IsolationForest}, \texttt{ECOD}, \texttt{COPOD}, \texttt{RealNVP}) are evaluated across identical five-seed splits (42--46). Single-CPU speeds are timed on an Apple M1 Pro ARM64 CPU (15\,W active power); GPU speeds and real board energies are metered at 100\,Hz via \texttt{pynvml} on one NVIDIA L20 GPU (46\,GB VRAM, CUDA 12.4, steady-state loops $\ge 3$\,s, idle 85.5\,W). Multi-archive spotlight vetting queries 14 VizieR/CfA catalogs grouped into up to 13 archival counterpart tracks (LAMOST DR7, TESS TIC v8.2, ASAS-SN/ZTF, VSX, eROSITA eRASS1, Chandra CSC2, Swift 2SXPS, GALEX AIS, AllWISE, NVSS, APOGEE DR16, 4XMM-DR13, SB9) under strict instrument error circles. Five-seed paired $t$-tests quantify training/split reproducibility and are supplemented by 1,000-resample paired test-set bootstrap 95\% CIs ($p_{\mathrm{boot}}$) and Holm--Bonferroni correction (Supplementary Note~1). Large language model (LLM) assistants were used solely for language polishing of the manuscript text and auxiliary coding assistance; all scientific hypotheses, mathematical derivations, data queries, statistical analyses, and astrophysical interpretations were conceived, executed, and independently verified by the authors.

\section*{Data availability}
Public core survey catalogs and benchmark datasets analyzed are openly available: ESA Gaia DR4 catalogs and continuous XP/RVS spectra (Dec 2026 release) via the ESA Gaia Archive (\url{https://gea.esac.esa.int/archive/}), ESA Euclid DR1-Foundation (Nov 2026 release) via the ESA Euclid Science Archive (\url{https://eas.esac.esa.int/}), live 2026 Rubin LSST alerts via Fink (\url{https://lsst.fink-portal.org/}), \texttt{StarEmbed/ZTF\_40k} and Multimodal Universe PLAsTiCC via HuggingFace, IRSA ZTF light curves via NASA/IPAC IRSA, TESS and GALEX photometry via MAST, and multi-wavelength cross-matches via VizieR (\url{https://vizier.cfa.harvard.edu/}), public LAMOST DR12 v2.0 (\url{https://www.lamost.org/dr12/v2.0/}), public GALAH DR4 (\url{https://cloud.datacentral.org.au/teamdata/GALAH/public/GALAH_DR4/}), and public SkyMapper DR4 (\url{https://skymapper.anu.edu.au/}). Supplementary 2024--2026 LAMOST DR13 v1.0 and DR14 v0 spectra are proprietary during LAMOST's scheduled data-release period and were accessed under authorized LAMOST data policy (\url{https://www.lamost.org/dr13/v1.0/}); derived radial velocities and line indices are provided in Source Data. Curated candidate catalogs, Source Data, and timestamped public-data verification bundles are archived openly on Skydex (\url{https://skydex.org/u/BinYang-tju}); a runnable referee verification bundle (\texttt{paper\_na\_referee\_code\_and\_source\_data.zip}) accompanies the journal submission and will be archived under a permanent public Zenodo DOI upon publication.

\section*{Code availability}
All PyTorch implementations of the continuous B-spline MPS Born machine, analytical POVM/Kraus operators, surprisal decomposition, conditional posterior and reduced-state mutual information solvers, Stage-2 LLR, multi-stage dark-companion vetting scripts, and L20 \texttt{NVML} harnesses are provided for referee verification in the accompanying code and Source Data archive (excluding only proprietary LAMOST DR13/DR14 raw FITS spectra) and will be released openly on GitHub and Zenodo upon publication.

{\small
\setlength{\bibsep}{1.0pt}
\bibliographystyle{naturemag}
\bibliography{references_na}

\begin{thebibliography}{10}
\expandafter\ifx\csname url\endcsname\relax
  \def\url#1{\texttt{#1}}\fi
\expandafter\ifx\csname urlprefix\endcsname\relax\def\urlprefix{URL }\fi
\providecommand{\bibinfo}[2]{#2}
\providecommand{\eprint}[2][]{\url{#2}}

\bibitem{Chornay2026}
\bibinfo{author}{Chornay, N.} \emph{et~al.}
\newblock \bibinfo{title}{{Gaia Data Release 4}: Supervised classification of
  variable sources}.
\newblock \emph{\bibinfo{journal}{Astron. Astrophys.}}  (\bibinfo{year}{2026}).
\newblock \bibinfo{note}{Preprint at https://arxiv.org/abs/2612.02893}.

\bibitem{Gavras2026}
\bibinfo{author}{Gavras, P.} \emph{et~al.}
\newblock \bibinfo{title}{{Gaia Data Release 4}: General variability
  detection}.
\newblock \emph{\bibinfo{journal}{Astron. Astrophys.}}  (\bibinfo{year}{2026}).
\newblock \bibinfo{note}{Preprint at https://arxiv.org/abs/2612.05842}.

\bibitem{Bellm2019}
\bibinfo{author}{Bellm, E.~C.} \emph{et~al.}
\newblock \bibinfo{title}{The {Zwicky Transient Facility}: System overview,
  performance, and first results}.
\newblock \emph{\bibinfo{journal}{Publ. Astron. Soc. Pac.}}
  \textbf{\bibinfo{volume}{131}}, \bibinfo{pages}{018002}
  (\bibinfo{year}{2019}).

\bibitem{Li2025StarEmbed}
\bibinfo{author}{Li, W.} \emph{et~al.}
\newblock \bibinfo{title}{{StarEmbed}: Benchmarking time series foundation
  models on astronomical observations of variable stars}.
\newblock \bibinfo{howpublished}{Preprint at https://arxiv.org/abs/2510.06200}
  (\bibinfo{year}{2025}).

\bibitem{Mellier2025Euclid}
\bibinfo{author}{Mellier, Y.} \emph{et~al.}
\newblock \bibinfo{title}{{Euclid}. {I}. {Overview} of the {Euclid} mission}.
\newblock \emph{\bibinfo{journal}{Astron. Astrophys.}}
  \textbf{\bibinfo{volume}{697}}, \bibinfo{pages}{A1} (\bibinfo{year}{2025}).

\bibitem{Ivezic2019}
\bibinfo{author}{Ivezi{\'c}, {\v{Z}}.} \emph{et~al.}
\newblock \bibinfo{title}{{LSST}: From science drivers to reference design and
  anticipated data products}.
\newblock \emph{\bibinfo{journal}{Astrophys. J.}}
  \textbf{\bibinfo{volume}{873}}, \bibinfo{pages}{111} (\bibinfo{year}{2019}).

\bibitem{Moller2021Fink}
\bibinfo{author}{M{\"o}ller, A.} \emph{et~al.}
\newblock \bibinfo{title}{{Fink}, a new generation of broker for the {LSST}
  community}.
\newblock \emph{\bibinfo{journal}{Mon. Not. R. Astron. Soc.}}
  \textbf{\bibinfo{volume}{501}}, \bibinfo{pages}{3272--3288}
  (\bibinfo{year}{2021}).

\bibitem{Gong2019}
\bibinfo{author}{Gong, Y.} \emph{et~al.}
\newblock \bibinfo{title}{Cosmology from the {Chinese Space Station Optical
  Survey (CSS-OS)}}.
\newblock \emph{\bibinfo{journal}{Astrophys. J.}}
  \textbf{\bibinfo{volume}{883}}, \bibinfo{pages}{203} (\bibinfo{year}{2019}).

\bibitem{Zhan2021}
\bibinfo{author}{Zhan, H.}
\newblock \bibinfo{title}{The wide-field multiband imaging and slitless
  spectroscopy survey to be carried out by the {Survey Space Telescope} of
  {China Manned Space Program}}.
\newblock \emph{\bibinfo{journal}{Chin. Sci. Bull.}}
  \textbf{\bibinfo{volume}{66}}, \bibinfo{pages}{1290--1298}
  (\bibinfo{year}{2021}).

\bibitem{ElBadry2023}
\bibinfo{author}{El-Badry, K.} \emph{et~al.}
\newblock \bibinfo{title}{A {Sun}-like star orbiting a black hole}.
\newblock \emph{\bibinfo{journal}{Mon. Not. R. Astron. Soc.}}
  \textbf{\bibinfo{volume}{518}}, \bibinfo{pages}{1057--1085}
  (\bibinfo{year}{2023}).

\bibitem{GalYam2019}
\bibinfo{author}{Gal-Yam, A.}
\newblock \bibinfo{title}{The most luminous supernovae}.
\newblock \emph{\bibinfo{journal}{Annu. Rev. Astron. Astrophys.}}
  \textbf{\bibinfo{volume}{57}}, \bibinfo{pages}{305--333}
  (\bibinfo{year}{2019}).

\bibitem{Gezari2021}
\bibinfo{author}{Gezari, S.}
\newblock \bibinfo{title}{Tidal disruption events}.
\newblock \emph{\bibinfo{journal}{Annu. Rev. Astron. Astrophys.}}
  \textbf{\bibinfo{volume}{59}}, \bibinfo{pages}{21--58}
  (\bibinfo{year}{2021}).

\bibitem{Metzger2020}
\bibinfo{author}{Metzger, B.~D.}
\newblock \bibinfo{title}{Kilonovae}.
\newblock \emph{\bibinfo{journal}{Living Rev. Relativ.}}
  \textbf{\bibinfo{volume}{23}}, \bibinfo{pages}{1} (\bibinfo{year}{2020}).

\bibitem{Wyrzykowski2023}
\bibinfo{author}{Wyrzykowski, {\L}.} \emph{et~al.}
\newblock \bibinfo{title}{{Gaia Data Release 3}: Microlensing events from all
  over the sky}.
\newblock \emph{\bibinfo{journal}{Astron. Astrophys.}}
  \textbf{\bibinfo{volume}{674}}, \bibinfo{pages}{A23} (\bibinfo{year}{2023}).

\bibitem{Pruzhinskaya2019}
\bibinfo{author}{Pruzhinskaya, M.~V.} \emph{et~al.}
\newblock \bibinfo{title}{Anomaly detection in the {Open Supernova Catalog}}.
\newblock \emph{\bibinfo{journal}{Mon. Not. R. Astron. Soc.}}
  \textbf{\bibinfo{volume}{489}}, \bibinfo{pages}{3591--3608}
  (\bibinfo{year}{2019}).

\bibitem{Malanchev2021}
\bibinfo{author}{Malanchev, K.~L.} \emph{et~al.}
\newblock \bibinfo{title}{Anomaly detection in the {Zwicky Transient Facility
  DR3}}.
\newblock \emph{\bibinfo{journal}{Mon. Not. R. Astron. Soc.}}
  \textbf{\bibinfo{volume}{502}}, \bibinfo{pages}{5147--5175}
  (\bibinfo{year}{2021}).

\bibitem{Villar2021}
\bibinfo{author}{Villar, V.~A.} \emph{et~al.}
\newblock \bibinfo{title}{A deep-learning approach for live anomaly detection
  of extragalactic transients}.
\newblock \emph{\bibinfo{journal}{Astrophys. J. Suppl. Ser.}}
  \textbf{\bibinfo{volume}{255}}, \bibinfo{pages}{24} (\bibinfo{year}{2021}).

\bibitem{Ishida2021}
\bibinfo{author}{Ishida, {\'E}. E.~O.} \emph{et~al.}
\newblock \bibinfo{title}{Active anomaly detection for time-domain
  discoveries}.
\newblock \emph{\bibinfo{journal}{Astron. Astrophys.}}
  \textbf{\bibinfo{volume}{650}}, \bibinfo{pages}{A195} (\bibinfo{year}{2021}).

\bibitem{Lochner2021}
\bibinfo{author}{Lochner, M.} \& \bibinfo{author}{Bassett, B.~A.}
\newblock \bibinfo{title}{{Astronomaly}: Personalised active anomaly detection
  in astronomical data}.
\newblock \emph{\bibinfo{journal}{Astron. Comput.}}
  \textbf{\bibinfo{volume}{36}}, \bibinfo{pages}{100481}
  (\bibinfo{year}{2021}).

\bibitem{Muthukrishna2022}
\bibinfo{author}{Muthukrishna, D.}, \bibinfo{author}{Mandel, K.~S.},
  \bibinfo{author}{Lochner, M.}, \bibinfo{author}{Webb, S.} \&
  \bibinfo{author}{Narayan, G.}
\newblock \bibinfo{title}{Real-time detection of anomalies in large-scale
  transient surveys}.
\newblock \emph{\bibinfo{journal}{Mon. Not. R. Astron. Soc.}}
  \textbf{\bibinfo{volume}{517}}, \bibinfo{pages}{393--419}
  (\bibinfo{year}{2022}).

\bibitem{Dinh2017}
\bibinfo{author}{Dinh, L.}, \bibinfo{author}{Sohl-Dickstein, J.} \&
  \bibinfo{author}{Bengio, S.}
\newblock \bibinfo{title}{Density estimation using {Real NVP}}.
\newblock In \emph{\bibinfo{booktitle}{International Conference on Learning
  Representations}} (\bibinfo{year}{2017}).

\bibitem{Durkan2019}
\bibinfo{author}{Durkan, C.}, \bibinfo{author}{Bekasov, A.},
  \bibinfo{author}{Murray, I.} \& \bibinfo{author}{Papamakarios, G.}
\newblock \bibinfo{title}{Neural spline flows}.
\newblock In \emph{\bibinfo{booktitle}{Advances in Neural Information
  Processing Systems}}, vol.~\bibinfo{volume}{32}, \bibinfo{pages}{7511--7522}
  (\bibinfo{year}{2019}).

\bibitem{Nalisnick2019}
\bibinfo{author}{Nalisnick, E.}, \bibinfo{author}{Matsukawa, A.},
  \bibinfo{author}{Teh, Y.~W.}, \bibinfo{author}{Gorur, D.} \&
  \bibinfo{author}{Lakshminarayanan, B.}
\newblock \bibinfo{title}{Do deep generative models know what they don't know?}
\newblock In \emph{\bibinfo{booktitle}{International Conference on Learning
  Representations}} (\bibinfo{year}{2019}).

\bibitem{Ho2020}
\bibinfo{author}{Ho, J.}, \bibinfo{author}{Jain, A.} \&
  \bibinfo{author}{Abbeel, P.}
\newblock \bibinfo{title}{Denoising diffusion probabilistic models}.
\newblock In \emph{\bibinfo{booktitle}{Advances in Neural Information
  Processing Systems}}, vol.~\bibinfo{volume}{33}, \bibinfo{pages}{6840--6851}
  (\bibinfo{year}{2020}).

\bibitem{He2022MAE}
\bibinfo{author}{He, K.} \emph{et~al.}
\newblock \bibinfo{title}{Masked autoencoders are scalable vision learners}.
\newblock In \emph{\bibinfo{booktitle}{Proc. IEEE/CVF Conference on Computer
  Vision and Pattern Recognition}}, \bibinfo{pages}{16000--16009}
  (\bibinfo{year}{2022}).

\bibitem{Schollwock2011}
\bibinfo{author}{Schollw{\"o}ck, U.}
\newblock \bibinfo{title}{The density-matrix renormalization group in the age
  of matrix product states}.
\newblock \emph{\bibinfo{journal}{Ann. Phys.}} \textbf{\bibinfo{volume}{326}},
  \bibinfo{pages}{96--192} (\bibinfo{year}{2011}).

\bibitem{Stoudenmire2016}
\bibinfo{author}{Stoudenmire, E.~M.} \& \bibinfo{author}{Schwab, D.~J.}
\newblock \bibinfo{title}{Supervised learning with quantum-inspired tensor
  networks}.
\newblock In \emph{\bibinfo{booktitle}{Advances in Neural Information
  Processing Systems}}, vol.~\bibinfo{volume}{29}, \bibinfo{pages}{4799--4807}
  (\bibinfo{year}{2016}).

\bibitem{Han2018}
\bibinfo{author}{Han, Z.-Y.}, \bibinfo{author}{Wang, J.}, \bibinfo{author}{Fan,
  H.}, \bibinfo{author}{Wang, L.} \& \bibinfo{author}{Zhang, P.}
\newblock \bibinfo{title}{Unsupervised generative modeling using matrix product
  states}.
\newblock \emph{\bibinfo{journal}{Phys. Rev. X}} \textbf{\bibinfo{volume}{8}},
  \bibinfo{pages}{031012} (\bibinfo{year}{2018}).

\bibitem{Grant2018}
\bibinfo{author}{Grant, E.} \emph{et~al.}
\newblock \bibinfo{title}{Hierarchical quantum classifiers}.
\newblock \emph{\bibinfo{journal}{npj Quantum Inf.}}
  \textbf{\bibinfo{volume}{4}}, \bibinfo{pages}{65} (\bibinfo{year}{2018}).

\bibitem{Bradley2020}
\bibinfo{author}{Bradley, T.-D.}, \bibinfo{author}{Stoudenmire, E.~M.} \&
  \bibinfo{author}{Terilla, J.}
\newblock \bibinfo{title}{Modeling sequences with quantum states: a look under
  the hood}.
\newblock \emph{\bibinfo{journal}{Mach. Learn. Sci. Technol.}}
  \textbf{\bibinfo{volume}{1}}, \bibinfo{pages}{035008} (\bibinfo{year}{2020}).

\bibitem{Wang2020TNAD}
\bibinfo{author}{Wang, J.}, \bibinfo{author}{Roberts, C.},
  \bibinfo{author}{Vidal, G.} \& \bibinfo{author}{Leichenauer, S.}
\newblock \bibinfo{title}{Anomaly detection with tensor networks}.
\newblock \bibinfo{howpublished}{Preprint at https://arxiv.org/abs/2006.02516}
  (\bibinfo{year}{2020}).

\bibitem{Araz2021}
\bibinfo{author}{Araz, J.~Y.} \& \bibinfo{author}{Spannowsky, M.}
\newblock \bibinfo{title}{Quantum-inspired event reconstruction with tensor
  networks: Matrix product states}.
\newblock \emph{\bibinfo{journal}{J. High Energy Phys.}}
  \textbf{\bibinfo{volume}{2021}}, \bibinfo{pages}{112} (\bibinfo{year}{2021}).

\bibitem{Huang2021}
\bibinfo{author}{Huang, H.-Y.} \emph{et~al.}
\newblock \bibinfo{title}{Power of data in quantum machine learning}.
\newblock \emph{\bibinfo{journal}{Nat. Commun.}} \textbf{\bibinfo{volume}{12}},
  \bibinfo{pages}{2631} (\bibinfo{year}{2021}).

\bibitem{Cerezo2025}
\bibinfo{author}{Cerezo, M.} \emph{et~al.}
\newblock \bibinfo{title}{Does provable absence of barren plateaus imply
  classical simulability?}
\newblock \emph{\bibinfo{journal}{Nat. Commun.}} \textbf{\bibinfo{volume}{16}},
  \bibinfo{pages}{7907} (\bibinfo{year}{2025}).

\bibitem{Eisert2010}
\bibinfo{author}{Eisert, J.}, \bibinfo{author}{Cramer, M.} \&
  \bibinfo{author}{Plenio, M.~B.}
\newblock \bibinfo{title}{Colloquium: Area laws for the entanglement entropy}.
\newblock \emph{\bibinfo{journal}{Rev. Mod. Phys.}}
  \textbf{\bibinfo{volume}{82}}, \bibinfo{pages}{277--306}
  (\bibinfo{year}{2010}).

\bibitem{Li2023ECOD}
\bibinfo{author}{Li, Z.} \emph{et~al.}
\newblock \bibinfo{title}{{ECOD}: Unsupervised outlier detection using
  empirical cumulative distribution functions}.
\newblock \emph{\bibinfo{journal}{IEEE Trans. Knowl. Data Eng.}}
  \textbf{\bibinfo{volume}{35}}, \bibinfo{pages}{12181--12193}
  (\bibinfo{year}{2023}).

\bibitem{Li2020COPOD}
\bibinfo{author}{Li, Z.}, \bibinfo{author}{Zhao, Y.}, \bibinfo{author}{Botta,
  N.}, \bibinfo{author}{Ionescu, C.} \& \bibinfo{author}{Hu, X.}
\newblock \bibinfo{title}{{COPOD}: Copula-based outlier detection}.
\newblock In \emph{\bibinfo{booktitle}{2020 IEEE International Conference on
  Data Mining (ICDM)}}, \bibinfo{pages}{1118--1123} (\bibinfo{year}{2020}).

\bibitem{MacLeod2019}
\bibinfo{author}{MacLeod, C.~L.} \emph{et~al.}
\newblock \bibinfo{title}{Changing-look quasar candidates: First results from
  follow-up spectroscopy of highly optically variable quasars}.
\newblock \emph{\bibinfo{journal}{Astrophys. J.}}
  \textbf{\bibinfo{volume}{874}}, \bibinfo{pages}{8} (\bibinfo{year}{2019}).

\bibitem{Graham2020}
\bibinfo{author}{Graham, M.~J.} \emph{et~al.}
\newblock \bibinfo{title}{Understanding extreme quasar optical variability with
  {CRTS} -- {II}. changing-state quasars}.
\newblock \emph{\bibinfo{journal}{Mon. Not. R. Astron. Soc.}}
  \textbf{\bibinfo{volume}{491}}, \bibinfo{pages}{4925--4948}
  (\bibinfo{year}{2020}).

\bibitem{Green2022}
\bibinfo{author}{Green, P.~J.} \emph{et~al.}
\newblock \bibinfo{title}{The {Time Domain Spectroscopic Survey}: Changing-look
  quasar candidates from multi-epoch spectroscopy in {SDSS-IV}}.
\newblock \emph{\bibinfo{journal}{Astrophys. J.}}
  \textbf{\bibinfo{volume}{933}}, \bibinfo{pages}{180} (\bibinfo{year}{2022}).

\bibitem{Gomel2023}
\bibinfo{author}{Gomel, R.} \emph{et~al.}
\newblock \bibinfo{title}{{Gaia Data Release 3}: Ellipsoidal variables with
  possible black hole or neutron star secondaries}.
\newblock \emph{\bibinfo{journal}{Astron. Astrophys.}}
  \textbf{\bibinfo{volume}{674}}, \bibinfo{pages}{A19} (\bibinfo{year}{2023}).

\bibitem{Morris1985}
\bibinfo{author}{Morris, S.~L.}
\newblock \bibinfo{title}{The ellipsoidal variable stars}.
\newblock \emph{\bibinfo{journal}{Astrophys. J.}}
  \textbf{\bibinfo{volume}{295}}, \bibinfo{pages}{143--152}
  (\bibinfo{year}{1985}).

\bibitem{GentileFusillo2021}
\bibinfo{author}{Gentile~Fusillo, N.~P.} \emph{et~al.}
\newblock \bibinfo{title}{A catalogue of white dwarfs in {Gaia EDR3}}.
\newblock \emph{\bibinfo{journal}{Mon. Not. R. Astron. Soc.}}
  \textbf{\bibinfo{volume}{508}}, \bibinfo{pages}{3877--3896}
  (\bibinfo{year}{2021}).

\bibitem{Kessler2019}
\bibinfo{author}{Kessler, R.} \emph{et~al.}
\newblock \bibinfo{title}{Models and simulations for the {Photometric LSST
  Astronomical Time Series Classification Challenge (PLAsTiCC)}}.
\newblock \emph{\bibinfo{journal}{Publ. Astron. Soc. Pac.}}
  \textbf{\bibinfo{volume}{131}}, \bibinfo{pages}{094501}
  (\bibinfo{year}{2019}).

\bibitem{MMU2024}
\bibinfo{author}{{The Multimodal Universe Collaboration}}.
\newblock \bibinfo{title}{The {Multimodal Universe}: Enabling large-scale
  machine learning with {100\,TB} of astronomical scientific data}.
\newblock In \emph{\bibinfo{booktitle}{Advances in Neural Information
  Processing Systems}}, vol.~\bibinfo{volume}{37},
  \bibinfo{pages}{57841--57913} (\bibinfo{year}{2024}).

\bibitem{Peharz2020EiNet}
\bibinfo{author}{Peharz, R.} \emph{et~al.}
\newblock \bibinfo{title}{Einsum networks: Fast and scalable learning of
  tractable probabilistic circuits}.
\newblock In \emph{\bibinfo{booktitle}{Proceedings of the 37th International
  Conference on Machine Learning (ICML), PMLR}}, vol. \bibinfo{volume}{119},
  \bibinfo{pages}{7563--7574} (\bibinfo{year}{2020}).

\bibitem{Glasser2019Expressive}
\bibinfo{author}{Glasser, I.}, \bibinfo{author}{Sweke, R.},
  \bibinfo{author}{Pancotti, N.}, \bibinfo{author}{Eisert, J.} \&
  \bibinfo{author}{Cirac, J.~I.}
\newblock \bibinfo{title}{Expressive power of tensor-network factorizations for
  probabilistic modeling}.
\newblock In \emph{\bibinfo{booktitle}{Advances in Neural Information
  Processing Systems (NeurIPS)}}, vol.~\bibinfo{volume}{32},
  \bibinfo{pages}{1498--1510} (\bibinfo{year}{2019}).

\bibitem{Schon2005}
\bibinfo{author}{Sch{\"o}n, C.}, \bibinfo{author}{Solano, E.},
  \bibinfo{author}{Verstraete, F.}, \bibinfo{author}{Cirac, J.~I.} \&
  \bibinfo{author}{Wolf, M.~M.}
\newblock \bibinfo{title}{Sequential generation of entangled multiqubit
  states}.
\newblock \emph{\bibinfo{journal}{Phys. Rev. Lett.}}
  \textbf{\bibinfo{volume}{95}}, \bibinfo{pages}{110503}
  (\bibinfo{year}{2005}).

\bibitem{Andrae2018}
\bibinfo{author}{Andrae, R.} \emph{et~al.}
\newblock \bibinfo{title}{{Gaia Data Release 2}: First stellar parameters from
  {Apsis}}.
\newblock \emph{\bibinfo{journal}{Astron. Astrophys.}}
  \textbf{\bibinfo{volume}{616}}, \bibinfo{pages}{A8} (\bibinfo{year}{2018}).

\bibitem{Eggleton1983}
\bibinfo{author}{Eggleton, P.~P.}
\newblock \bibinfo{title}{Approximations to the radii of {Roche} lobes}.
\newblock \emph{\bibinfo{journal}{Astrophys. J.}}
  \textbf{\bibinfo{volume}{268}}, \bibinfo{pages}{368--369}
  (\bibinfo{year}{1983}).

\bibitem{Buder2025GALAH}
\bibinfo{author}{Buder, S.} \emph{et~al.}
\newblock \bibinfo{title}{The {GALAH Survey}: {Data Release 4}}.
\newblock \emph{\bibinfo{journal}{Publ. Astron. Soc. Aust.}}
  \textbf{\bibinfo{volume}{42}}, \bibinfo{pages}{e051} (\bibinfo{year}{2025}).

\bibitem{Onken2024SkyMapper}
\bibinfo{author}{Onken, C.~A.} \emph{et~al.}
\newblock \bibinfo{title}{{SkyMapper Southern Survey}: {Data Release 4}}.
\newblock \emph{\bibinfo{journal}{Publ. Astron. Soc. Aust.}}
  \textbf{\bibinfo{volume}{41}}, \bibinfo{pages}{e061} (\bibinfo{year}{2024}).

\bibitem{Beck2024}
\bibinfo{author}{Beck, P.~G.} \emph{et~al.}
\newblock \bibinfo{title}{Constraining stellar and orbital co-evolution through
  ensemble seismology of solar-like oscillators in binary systems: {A} census
  of oscillating red giants and dwarf stars in {Gaia DR3} binaries}.
\newblock \emph{\bibinfo{journal}{Astron. Astrophys.}}
  \textbf{\bibinfo{volume}{682}}, \bibinfo{pages}{A7} (\bibinfo{year}{2024}).

\bibitem{Pieck2026}
\bibinfo{author}{Pieck, C.}
\newblock \bibinfo{title}{Beyond standard {Gaia DR4} non-single-star catalogs:
  Joint along-scan epoch-astrometry, radial-velocity, and line-blanketed {SED}
  characterization of compact-companion binaries and hierarchical triples}.
\newblock \bibinfo{howpublished}{Preprint at
  https://doi.org/10.5281/zenodo.25540008} (\bibinfo{year}{2026}).

\end{thebibliography}
}

\vspace{-6pt}
\section*{Acknowledgements}
We thank the ESA Gaia DPAC, ESA Euclid Consortium, Vera C.\ Rubin Observatory and Fink broker teams, and the ZTF, TESS, GALEX, GALAH, SkyMapper, LSST/PLAsTiCC, eROSITA, ASAS-SN, and VizieR/CDS teams for public data releases. This work made use of the data from LAMOST (Large Sky Area Multi-Object Fiber Spectroscopic Telescope, also known as the Guoshoujing Telescope) (\url{https://cstr.cn/31118.02.LAMOST}). LAMOST is a Chinese national mega-science facility, operated by National Astronomical Observatories, Chinese Academy of Sciences. We also thank open-science community reviewers on Skydex for constructive early feedback that highlighted stripped-giant Algol, UV-excess, and equal-mass inner-binary mimics and motivated our multi-stage falsification audit.

\vspace{-6pt}
\section*{Author contributions}
B.Y.\ conceived the framework, implemented the MPS Born machine and multi-archive discovery and falsification pipelines, performed the experiments, and drafted the manuscript. C.Y.\ supervised the research, guided the methodological and astrophysical design, and revised the manuscript.

\vspace{-6pt}
\section*{Competing interests}
The authors declare no competing interests.

\clearpage
\setcounter{figure}{0}
\setcounter{table}{0}
\renewcommand{\figurename}{Extended Data Fig.}
\renewcommand{\tablename}{Extended Data Table}

\begin{figure*}[t]
  \centering
  \includegraphics[width=\textwidth]{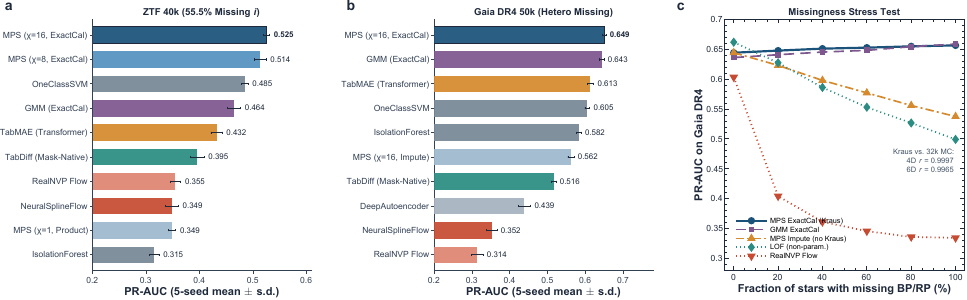}
  \caption{\textbf{Five-seed unsupervised anomaly detection benchmarks and missing-band robustness.}
  \textbf{a}, Real on-sky \texttt{StarEmbed/ZTF\_40k} (42,585 stars, native $55.5\%$ missing $i$-band): PR-AUC mean $\pm$ s.d.\ across five seeds.
  \textbf{b}, All-sky unbiased ESA Gaia DR4 50k heterogeneous missing-band stream (51,733 stars, five seeds): PR-AUC across ten competing models.
  \textbf{c}, Missingness severity stress test sweeping missing-$BP/RP$ fraction from $0\%$ to $100\%$, showing exact Kraus invariance matching 32,768-sample Monte Carlo quadrature to $r=0.9997$ (4D) and $r=0.9965$ (6D; inset).}
  \label{edfig:1}
\end{figure*}

\begin{figure*}[t]
  \centering
  \includegraphics[width=\textwidth]{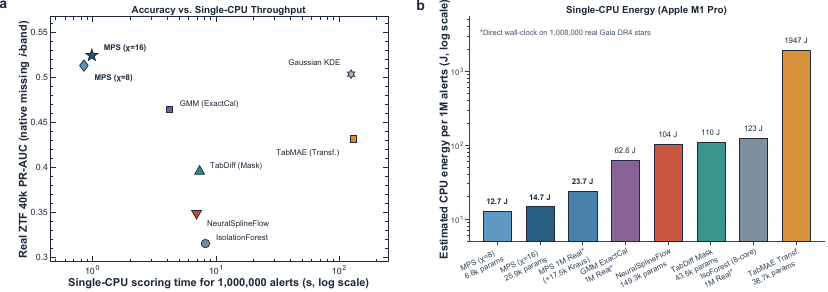}
  \caption{\textbf{Single-CPU accuracy--throughput Pareto frontier and Green-AI energy scaling.}
  \textbf{a}, Real \texttt{StarEmbed/ZTF\_40k} PR-AUC versus single-CPU scoring time per $10^6$ alerts (log scale), placing MPS ($\chi=8,16$) at the top-left Pareto optimum ($>10^6\,\mathrm{obj\,s^{-1}}$ and \#1 PR-AUC).
  \textbf{b}, Estimated single-CPU energy per $10^6$ alerts (15\,W Apple M1 Pro CPU) and parameter counts across MPS, direct full-archive 296.7M/1M baselines ($4.24$\,kJ total / $14.3$\,J/$10^6$ for 100\% Gaia DR4), and modern deep OOD models ($8.2$--$153\times$ lower energy).}
  \label{edfig:2}
\end{figure*}

\clearpage
\begin{figure*}[t]
  \centering
  \includegraphics[width=\textwidth]{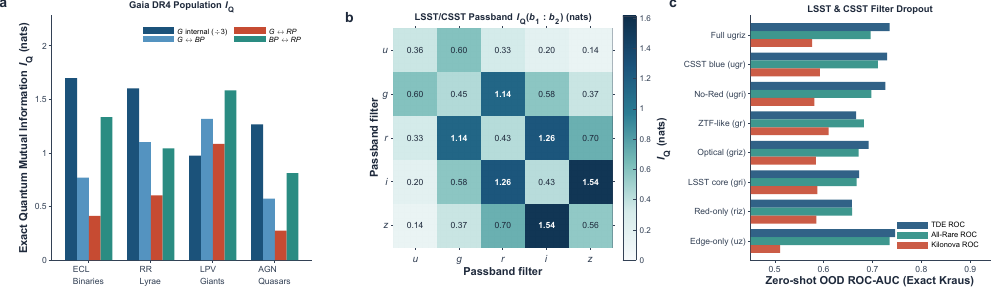}
  \caption{\textbf{Exact two-site quantum mutual information $I_Q(i:j)$ fingerprints stellar variability physics and guides LSST/CSST filter design.}
  \textbf{a}, Population-specific reduced-state mutual information across real Gaia DR4 eclipsing binaries (\texttt{ECL}), RR~Lyrae (\texttt{RR}), long-period variables (\texttt{LPV}), and quasars (\texttt{AGN}), contrasting geometric, TiO-chromatic, pulsational, and accretion-disk variability profiles.
  \textbf{b}, Exact $5\times 5$ passband reduced-state mutual information matrix $I_Q(b_1:b_2)$ learned from simulated normal LSST/PLAsTiCC supernovae across $u,g,r,i,z$, contrasting strongly coupled optical cores ($r,i$) against the weakest-coupled $u$-band channel.
  \textbf{c}, Anomaly-label-free rare-transient OOD ROC-AUC across simulated survey filter subsets evaluated with exact Kraus marginalization, quantifying the blue TDE/SLSN-I versus red kilonova filter-selection trade-off.}
  \label{edfig:3}
\end{figure*}

\begin{figure*}[t]
  \centering
  \includegraphics[width=\textwidth]{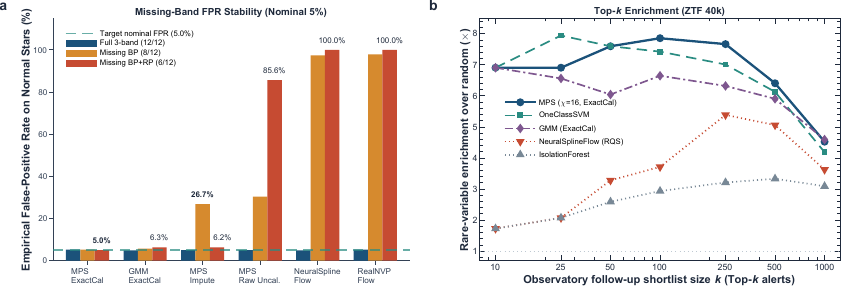}
  \caption{\textbf{Missing-band FPR calibration stability and operational Top-$k$ enrichment.}
  \textbf{a}, Empirical false-positive rate on normal Gaia DR4 test stars under a single universal $5.0\%$ trigger across full 3-band, missing-$BP$, and missing-$BP+RP$ streams: calibrated Kraus MPS preserves $5.12\%$, $5.15\%$, and $4.96\%$ FPR, whereas uncalibrated MPS ($85.6\%$) and imputed normalizing flows ($100.0\%$) saturate false alarms.
  \textbf{b}, Operational rare-variable enrichment over random across shortlist budgets $k\in[10,1000]$ on real \texttt{StarEmbed/ZTF\_40k}.}
  \label{edfig:4}
\end{figure*}

\clearpage
\begin{figure*}[t]
  \centering
  \includegraphics[width=\textwidth]{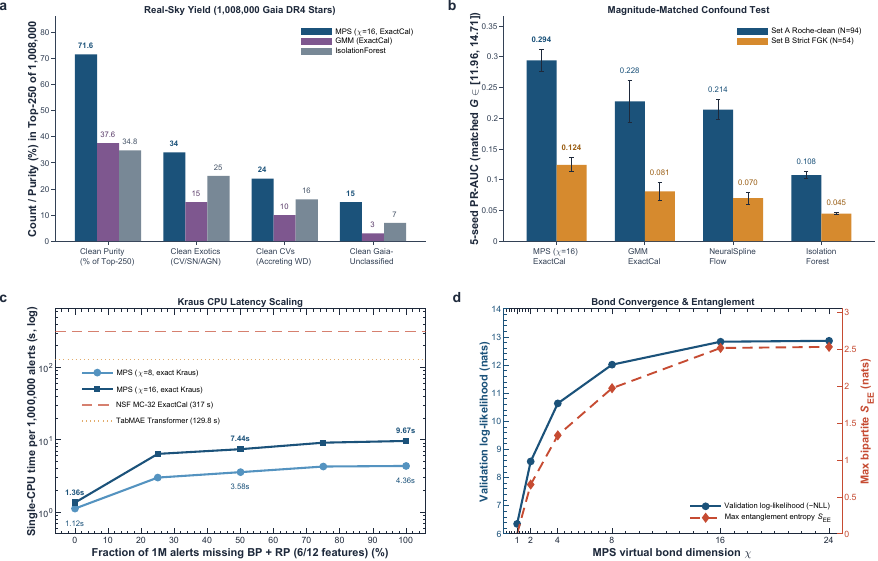}
  \caption{\textbf{Head-to-head real-sky yield, magnitude-matched confound control, worst-case Kraus latency, and Area-Law entanglement scaling.}
  \textbf{a}, Uniform 1,008,000-star Gaia DR4 Top-250 yield comparing MPS ($\chi=16$, $71.6\%$ clean) against \texttt{GMM} ($37.6\%$) and \texttt{IsolationForest} ($34.8\%$).
  \textbf{b}, Magnitude-matched ($G\in[11.96,14.71]$) five-seed missed dark-companion recovery ruling out bright/faint noise confounds.
  \textbf{c}, Single-CPU Kraus runtime scaling across $0\%$--$100\%$ six-feature dropout versus 32-sample MC \texttt{NeuralSplineFlow} ($316.9$\,s) and \texttt{TabMAE} ($129.8$\,s).
  \textbf{d}, Monotonic MPS validation log-likelihood and entanglement entropy convergence ($\chi=1\to 24$) and Area-Law site-ordering gain ($+1.06$\,nats; ROC-AUC $0.688\to 0.728$).}
  \label{edfig:5}
\end{figure*}

\begin{figure*}[t]
  \centering
  \includegraphics[width=\textwidth]{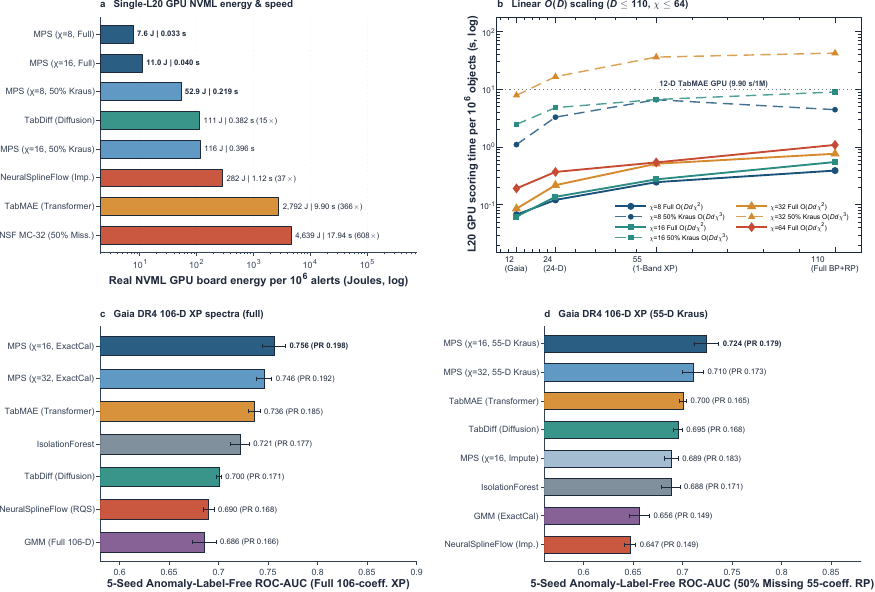}
  \caption{\textbf{Dual-platform NVIDIA L20 GPU real NVML energy metering, high-dimensional scaling, and 106-D Gaia DR4 continuous XP spectral anomaly detection.}
  \textbf{a}, Direct 100\,Hz \texttt{pynvml} hardware board energy and latency per $10^6$ alerts on one NVIDIA L20 GPU, showing MPS ($7.63$\,J, $0.033$\,s) outperforming deep baselines by $14.5$--$608\times$ in energy and $11.5$--$540\times$ in speed.
  \textbf{b}, Linear $\mathcal{O}(D)$ L20 GPU latency scaling across $D\in\{12,24,55,110\}$ and $\chi\in\{8,16,32,64\}$ under $<950$\,MB VRAM.
  \textbf{c}, Five-seed anomaly-label-free ROC-AUC (PR-AUC annotated) on 62,836 cleanly labeled 106-coefficient Gaia DR4 BP+RP XP spectra (drawn from 76,016 downloaded sources; $p\le 0.033$).
  \textbf{d}, Exact 55-coefficient missing-RP Kraus marginalization retaining \#1 ROC-AUC ($0.724\pm 0.013$, $+3.5$\,pp over imputed MPS, $p=0.0011$).}
  \label{edfig:6}
\end{figure*}

\clearpage
\begin{table*}[t]
\centering
\singlespacing
\caption{\textbf{Five-seed unsupervised anomaly detection across real multi-band surveys and single-CPU efficiency.} Mean $\pm$ s.d.\ over five random seeds (42--46). Bold denotes the best full/entangled model per column (excluding the unentangled $\chi=1$ product-state ablation). All models train with zero anomaly labels.}
\label{edtab:1}
\footnotesize
\setlength{\tabcolsep}{3.5pt}
\resizebox{\textwidth}{!}{%
\begin{tabular}{@{}lccccccc@{}}
\toprule
\multirow{2}{*}{\textbf{Model}} & \multicolumn{2}{c}{\textbf{ZTF 40k (Native 55.5\% Miss-$i$)}} & \multicolumn{2}{c}{\textbf{Gaia DR4 50k (Hetero Miss.)}} & \multicolumn{2}{c}{\textbf{Vetted Dark Comp.\ (PR-AUC)}} & \textbf{CPU 1M} \\
\cmidrule(lr){2-3} \cmidrule(lr){4-5} \cmidrule(lr){6-7}
 & PR-AUC & P@100 (\%) & PR-AUC & ROC-AUC & Set A ($N=94$) & Set B ($N=54$) & Time (s) \\
\midrule
\textbf{MPS ($\chi=16$, ExactCal)} & \textbf{0.525 $\pm$ 0.006} & \textbf{89.0 $\pm$ 1.1} & \textbf{0.649 $\pm$ 0.005} & \textbf{0.719 $\pm$ 0.004} & \textbf{0.118 $\pm$ 0.010} & \textbf{0.040 $\pm$ 0.011} & 0.98 \\
MPS ($\chi=8$, ExactCal) & 0.514 $\pm$ 0.011 & 88.4 $\pm$ 4.8 & 0.636 $\pm$ 0.003 & 0.717 $\pm$ 0.005 & 0.108 $\pm$ 0.013 & 0.036 $\pm$ 0.009 & \textbf{0.85} \\
MPS ($\chi=1$, Product) & 0.349 $\pm$ 0.007 & 41.8 $\pm$ 1.6 & 0.569 $\pm$ 0.004 & 0.643 $\pm$ 0.004 & 0.055 $\pm$ 0.008 & 0.023 $\pm$ 0.009 & 0.72 \\
\midrule
\textit{Modern Deep Baselines} & & & & & & & \\
TabMAE (Transformer, Mask) & 0.432 $\pm$ 0.010 & 72.8 $\pm$ 1.5 & 0.613 $\pm$ 0.009 & 0.683 $\pm$ 0.007 & 0.010 $\pm$ 0.001 & 0.005 $\pm$ 0.000 & 129.8 \\
TabDiff (Diffusion, Mask) & 0.395 $\pm$ 0.013 & 77.2 $\pm$ 3.5 & 0.516 $\pm$ 0.006 & 0.651 $\pm$ 0.005 & 0.021 $\pm$ 0.001 & 0.006 $\pm$ 0.001 & 7.35 \\
NeuralSplineFlow (MC-32, Cal)$^\dagger$ & 0.391 $\pm$ 0.004 & 45.0 $\pm$ 1.7 & 0.531 $\pm$ 0.020 & 0.669 $\pm$ 0.011 & 0.079 $\pm$ 0.023 & 0.021 $\pm$ 0.013 & 316.9 \\
NeuralSplineFlow (RQS, Imp.) & 0.349 $\pm$ 0.012 & 44.2 $\pm$ 2.1 & 0.352 $\pm$ 0.014 & 0.546 $\pm$ 0.015 & 0.079 $\pm$ 0.023 & 0.021 $\pm$ 0.013 & 6.94 \\
\midrule
\textit{Classical \& Parameter-Free Baselines} & & & & & & & \\
GMM (ExactCal) & 0.464 $\pm$ 0.013 & 75.4 $\pm$ 2.0 & 0.643 $\pm$ 0.007 & 0.715 $\pm$ 0.008 & 0.042 $\pm$ 0.012 & 0.008 $\pm$ 0.003 & 4.17$^*$ \\
OneClassSVM & 0.485 $\pm$ 0.006 & 84.8 $\pm$ 0.4 & 0.605 $\pm$ 0.006 & 0.687 $\pm$ 0.005 & 0.081 $\pm$ 0.014 & 0.029 $\pm$ 0.011 & $>$100 \\
IsolationForest & 0.315 $\pm$ 0.009 & 39.6 $\pm$ 3.0 & 0.582 $\pm$ 0.007 & 0.655 $\pm$ 0.008 & 0.038 $\pm$ 0.003 & 0.014 $\pm$ 0.001 & 8.20$^*$ \\
RealNVP Flow & 0.355 $\pm$ 0.010 & 71.6 $\pm$ 1.5 & 0.314 $\pm$ 0.016 & 0.509 $\pm$ 0.016 & 0.061 $\pm$ 0.019 & 0.017 $\pm$ 0.009 & 1.89 \\
ECOD / COPOD (Param.-Free) & 0.318 / 0.256 & 37.0 / 19.0 & 0.564 / 0.456 & 0.648 / 0.563 & 0.052 / 0.018 & 0.021 / 0.009 & --- \\
\bottomrule
\end{tabular}%
}
\vspace{3pt}
\begin{minipage}{\textwidth}
\scriptsize\singlespacing
\noindent $^*$Direct wall-clock scoring time per $10^6$ stars on one Apple M1 Pro CPU (all 1,788 Gaia DR4 \texttt{VariSummary} shards, 296.7M clean stars including 21.67M Kraus stars: MPS $\chi=8$: 282.9\,s [0.95\,s/1M], $\chi=16$: 457.2\,s [1.54\,s/1M]). $^\dagger$32-sample MC marginalization + entropy calibration; Set~A/B have 100\% complete 12-feature vectors so MC marginalization is not invoked. Complete 13-model metrics appear in Supplementary Tables~1 and~4.
\end{minipage}
\end{table*}

\begin{table*}[t]
\centering
\singlespacing
\caption{\textbf{Multi-stage-audited candidate Gaia DR4 dark massive companions and curated multi-survey spotlight recoveries.} Part~A lists eighteen unique previously unreported candidate dark massive companions (thirteen detached orbits---four top UV-vetted plus five additional northern LAMOST-vetted and four southern public GALAH DR4 $R=28{,}000$ + SkyMapper $u/v$-vetted systems, with \texttt{TYC 2455-01033-1} in both UV and LAMOST---and five eclipse-free ellipsoidal binaries) surviving RV-conjunction eclipse checks, photocenter-dilution cuts, empirical GALEX NUV / SkyMapper $u,v$ auditing, spectroscopic line-dilution tests, and multi-alias deduplication, led by ten systems independently vetted against single main-sequence companions with northern LAMOST DR12--DR14 and southern public GALAH DR4 optical spectroscopy. Part~B summarizes flagship 296.7M/1M Gaia DR4 blind-scan recoveries and uncataloged bursts. Detached companion masses $m_2$ are nominal values conditional on Gaia DR4 $M_1$ (e.g., $1.39$--$2.07\,M_\odot$ for $M_1=0.8$--$1.91\,M_\odot$ in \texttt{1820159654887120256}; Methods). Brackets denote Gaia DR4 $1\sigma$ lower bounds $m_{2,\mathrm{lower}}$ (GALAH-$M_1$ and $0.8\,M_\odot$ bounds for southern systems appear in Supplementary Table~5); slashes denote $M_1$-dependent mass ranges ($0.8\,M_\odot$ vs.\ Gaia $M_1$ for halo giant \texttt{3377957766460979840}; $0.4\,M_\odot$ stripped-giant vs.\ Gaia $M_1$ for ellipsoidal binaries). Coordinates are Gaia DR4 ICRS.}
\label{edtab:2}
\footnotesize
\setlength{\tabcolsep}{2.4pt}
\resizebox{\textwidth}{!}{%
\begin{tabular}{@{}llcccll@{}}
\toprule
\textbf{Gaia DR4 / Catalog ID} & \textbf{Track / Class} & \textbf{RA, Dec ($^\circ$, ICRS)} & \textbf{$G$ (mag) / $P_{\mathrm{orb}}$} & \textbf{Key Physical Metric} & \textbf{Independent Verification} & \textbf{Status} \\
\midrule
\multicolumn{7}{@{}l}{\textit{A. Eighteen Multi-Stage-Audited Candidate Gaia DR4 Dark Massive Companions (absent from Gaia DR3 NSS/BH catalogs \& searched literature)}} \\
\texttt{896314014879563648}  & UV+Spec \texttt{ORB\_SB1} & 109.3624, $+33.6112$ & $11.11$ / $1213$\,d & $m_2{=}1.68\,[1.55]\,M_\odot$, $i{=}92.3^\circ$, $f_{\mathrm{rat}}{=}{-}0.004$ & \textbf{LAMOST DR12--13 12-yr RV (1.37\,km/s) + $>15\sigma$ Ca\,K} & \textbf{LAMOST-vetted cand.} \\
\texttt{3377957766460979840} & Halo \texttt{ORB\_SB1} & 102.2736, $+21.0679$ & $11.40$ / $495.0$\,d & $m_2{=}1.48/1.95\,M_\odot$, $[\mathrm{Fe/H}]{=}{-}1.55$, $f_{\mathrm{rat}}{=}0.013$ & \textbf{LAMOST DR12--14 8-yr RV (1.26\,km/s, no blue/H$\alpha$)} & \textbf{LAMOST-vetted Halo} \\
\texttt{1820159654887120256} & Heavy \texttt{ORB\_SB1} & 300.2252, $+16.4397$ & $12.06$ / $1094$\,d & $m_2{=}2.07\,[1.96]\,M_\odot$, $e{=}0.016$, $f_{\mathrm{rat}}{=}0.004$ & \textbf{LAMOST DR12 LRS ($\mathrm{SNR}_g{=}137$, $+17.3\sigma$ A2V excl.)} & \textbf{LAMOST-vetted $2.1M_\odot$} \\
\texttt{2004376132288163072} & Heavy \texttt{ORB\_SB1} & 334.1009, $+53.3125$ & $12.90$ / $1796$\,d & $m_2{=}2.14\,[1.92]\,M_\odot$, $M_G{=}{+}0.68$, $f_{\mathrm{rat}}{=}0.027$ & \textbf{LAMOST DR13--14 6-ep MRS (2.30\,km/s, $>5\sigma$ A2V)} & \textbf{LAMOST-vetted $2.1M_\odot$} \\
\texttt{452470239087880448}  & Det.\ \texttt{ORB\_SB1} & 36.6828, $+53.4703$  & $11.01$ / $2139$\,d & $m_2{=}1.59\,[1.50]\,M_\odot$, $79\sigma$, $f_{\mathrm{rat}}{=}0.022$ & \textbf{LAMOST DR12--14 6-ep MRS (1.08\,km/s, 1.07\% H$\alpha$)} & \textbf{LAMOST-vetted cand.} \\
\texttt{3204967444533513600} & Bright \texttt{ORB\_SB1} & 68.3562, $-2.9664$  & $10.04$ / $1807$\,d & $m_2{=}1.46\,[1.40]\,M_\odot$, $236\sigma$, $f_{\mathrm{rat}}{=}0.008$ & \textbf{LAMOST DR12--13 9-yr LRS ($\mathrm{SNR}_g{=}378$, 10/10 clean)} & \textbf{LAMOST-vetted cand.} \\
\texttt{5286476512216959232} & S-sky \texttt{GALAH} & 100.3956, $-63.3892$ & $12.71$ / $1218$\,d & $m_2{=}1.55\,[1.46]\,M_\odot$, $e{=}0.339$, $f_{\mathrm{rat}}{=}{-}0.014$ & \textbf{GALAH DR4 $R{=}28$k (CCD1 0.977, CCF ${+}0.15\%$) + SM $u/v$} & \textbf{GALAH-vetted S-sky} \\
\texttt{6362128458495488512} & S-sky \texttt{GALAH} & 310.5211, $-78.3455$ & $12.34$ / $1218$\,d & $m_2{=}1.51\,[1.45]\,M_\odot$, $57.6\sigma$, $f_{\mathrm{rat}}{=}0.023$ & \textbf{GALAH DR4 $R{=}28$k (CCD1 0.980, CCF ${+}0.29\%$) + SM $u/v$} & \textbf{GALAH-vetted S-sky} \\
\texttt{4677064873898524800} & S-sky \texttt{GALAH} & 68.7069, $-62.8202$  & $10.65$ / $848.6$\,d & $m_2{=}1.50\,[1.44]\,M_\odot$, $e{=}0.542$, $f_{\mathrm{rat}}{=}0.029$ & \textbf{\texttt{TYC 8880-00532-1} GALAH $R{=}28$k (0.986, ${-}0.05\%$) + SM} & \textbf{GALAH-vetted S-sky} \\
\texttt{5478052665165275776} & S-sky \texttt{GALAH} & 94.1232, $-62.2603$  & $11.93$ / $497.2$\,d & $m_2{=}1.41\,[1.35]\,M_\odot$, $176\sigma$, $f_{\mathrm{rat}}{=}0.019$ & \textbf{GALAH DR4 3-ep $R{=}28$k ($\le 0.97$\,km/s, 0.973) + SM $u/v$} & \textbf{GALAH 3-ep (WD/NS)} \\
\texttt{6322657060506575872} & UV \texttt{ORB\_SB1} & 231.1077, $-6.2131$  & $9.01$ / $1446$\,d & $m_2{=}1.59\,[1.51]\,M_\odot$, $197\sigma$, $f_{\mathrm{rat}}{=}0.014$ & \texttt{TYC 5015-00637-1}, $\Delta\mathrm{NUV}{=}{-}0.01$, RVS ${-}0.95\%$ & UV/RVS-vetted cand. \\
\texttt{2235815598973332224} & UV \texttt{ORB\_SB1} & 296.9890, $+58.9906$ & $10.78$ / $390.4$\,d & $m_2{=}1.65\,[1.54]\,M_\odot$, $74\sigma$, $f_{\mathrm{rat}}{=}0.009$ & \texttt{TYC 3947-02558-1}, $\Delta\mathrm{NUV}{=}{+}0.01$, RVS $+3.58\%$ & Short-$P$ N-sky cand. \\
\texttt{2138396115678221440} & UV \texttt{ORB\_SB1} & 293.6117, $+54.2261$ & $10.99$ / $2015$\,d & $m_2{=}1.86\,[1.77]\,M_\odot$, $54\sigma$, $f_{\mathrm{rat}}{=}0.010$ & \texttt{TYC 3934-00312-1}, $\Delta\mathrm{NUV}{=}{-}0.44$ (edge), $1.2$\,mmag & Heavy N-sky cand. \\
\texttt{2009208966914852096} & Missed \texttt{SB1\_M1} & 349.2825, $+56.4675$ & $13.85$ / $43.75$\,d & $m_2{=}2.39/3.28\,M_\odot$, LLR \#3, $R_1/R_L{=}0.87$ & ZTF 567 ep ($A_2/A_1{=}31\times$), TESS 18k ($\mathrm{dip}_0{=}{-}0.022$) & N-sky 0-ecl.\ ELL lead \\
\texttt{164926263130116736}  & Missed \texttt{SB1\_M1} & 64.8514, $+29.7663$  & $13.10$ / $53.77$\,d & $m_2{=}1.44/2.14\,M_\odot$, MPS 99.6\%, $<5\%$ $G/RP$ & ZTF 3,837 ep ($A_2/A_1{=}21.5\times$), TESS 8.7k (0-ecl.) & N-sky 0-ecl.\ ELL \\
\texttt{447047241583012736}  & Missed \texttt{SB1\_M1} & 47.3746, $+53.7504$  & $14.40$ / $59.53$\,d & $m_2{=}1.42/2.28\,M_\odot$, LLR \#8, $R_1/R_L{=}1.00$ & ZTF 1,940 ep + TESS 17.9k (0-ecl.) + LAMOST MRS & N-sky 0-ecl.\ ELL \\
\texttt{5964684210833080064} & Missed \texttt{SB1\_M1} & 254.3282, $-43.5078$ & $13.31$ / $28.06$\,d & $m_2{=}1.60/2.16\,M_\odot$, $R_1/R_L{=}0.85$ & TESS 18.5k ($\mathrm{dip}_0{=}{-}0.029$), Gaia $A_2/A_1{=}23\times$ & S-sky 0-ecl.\ ELL \\
\texttt{5337911631850156032} & Missed \texttt{SB1\_M1} & 165.2472, $-61.6021$ & $14.01$ / $102.4$\,d & $m_2{=}1.51/2.58\,M_\odot$, MPS 91.4\% & Gaia 92 ep ($A_2/A_1{=}28\times$, $\mathrm{dip}_0{=}{-}0.002$) & S-sky 0-ecl.\ ELL \\
\midrule
\multicolumn{7}{@{}l}{\textit{B. Flagship 296.7M \& 1M Full-Sky Gaia DR4 Blind-Scan Multi-Wavelength Recoveries \& Uncataloged Extremes}} \\
\texttt{6167533970034510336} & 296.7M / \textbf{UNCL.} & 199.0333, $-33.6498$ & $18.78$ & $\Delta G{=}5.37$, $\mathrm{RUWE}{=}0.99$, 99.9998\% & \textbf{eROSITA} ($1.28''$), \textbf{Swift} ($0.59''$), \textbf{NVSS} $1.28$\,Jy & Flaring radio blazar \\
\texttt{4685624636344633728} & 296.7M / \textbf{UNCL.} & 16.1266, $-73.7730$  & $20.62$ & $\Delta G{=}7.35$, $\mathrm{RUWE}{=}1.22$, 99.99998\% & VSX \texttt{SMCN 2019-07a} (\texttt{NA}, $0.08''$) & Extragal.\ SMC nova \\
\texttt{4122623903580674432} & 296.7M / \textbf{UNCL.} & 262.3059, $-18.7706$ & $16.30$ & $\Delta G{=}9.99$, $\mathrm{RUWE}{=}1.24$, 99.99996\% & VSX \texttt{V2944 Oph} (\texttt{N}, $0.22''$) & $10$\,mag classical nova \\
\texttt{4055670994116293376} & 296.7M / $\mu$lens (\textbf{8/12}) & 268.2766, $-31.5707$ & $17.67$ & $\Delta G{=}2.65$, $N_{RP}{=}2$, Top 0.002\% Miss & Gaia \texttt{vari\_microlensing}, AllWISE & Kraus Miss-$RP$ $\mu$lens \\
\texttt{170329679884731008}  & 296.7M / \textbf{UNCL.} & 60.1074, $+32.5909$  & $14.03$ & $\Delta G{=}2.19$, $\mathrm{RUWE}{=}1.01$, 99.9999\% & \textbf{LAMOST DR7} ($0.01''$), 0 SIMBAD/VSX/ZTF & Uncat.\ N-sky var. \\
\texttt{842443236519461504}  & 1M / \textbf{UNCL.} & 168.3737, $+53.2274$ & $19.96$ & $\Delta G{=}2.20$, $\mathcal{A}_G{=}0.02$, 99.962\% & \textbf{CLQ} \texttt{SDSS J1113+5313}\cite{MacLeod2019,Green2022}, $z{=}0.239$ & Blind CLQ recovery \\
\texttt{5600451403391956480} & 1M / \textbf{UNCL.} & 118.6099, $-28.6290$ & $19.17$ & $\Delta G{=}2.56$, $\mathcal{A}_G{=}0.10$, 99.987\% & AllWISE $W1{-}W2{=}+0.94$, 0 SIMBAD/VSX/ZTF & Uncat.\ dusty burst \\
\bottomrule
\end{tabular}%
}
\end{table*}

\clearpage
\begin{table*}[t]
\centering
\singlespacing
\caption{\textbf{Unified POVM noise/censoring stress tests, cross-band surprisal decomposition, and conditional posterior five-seed benchmarks.} Part~A independently retrains five seeds under semi-synthetic faint-star noise on Gaia DR4 50k; Part~B evaluates semi-synthetic flux-limit censoring on real Euclid DR1-Foundation sources, exact surprisal decomposition, and conditional posteriors with zero per-mask retraining on identical held-out splits ($p$ values from five-seed paired $t$-tests).}
\label{edtab:3}
\scriptsize
\setlength{\tabcolsep}{4.5pt}
\resizebox{\textwidth}{!}{%
\begin{tabular}{@{}lcccccc@{}}
\toprule
\multicolumn{7}{@{}l}{\textbf{(A) Five-Seed Independently Retrained Heteroscedastic Faint-Star Injected-Noise Stress Test on Gaia DR4 50k (Nominal 5\% Trigger)}} \\
\textbf{Model} & \textbf{PR-AUC} & \textbf{ROC-AUC} & \textbf{Purity@100} & \textbf{Bright FPR} & \textbf{Faint FPR} & \textbf{$p$ (PR vs POVM)} \\
\midrule
\textbf{MPS POVM (Exact Analytical)} & \textbf{0.422 $\pm$ 0.021} & \textbf{0.665 $\pm$ 0.016} & \textbf{85.2\%} & 4.5\% & \textbf{4.3\%} & --- \\
MPS Point (Noise-Cal) & 0.395 $\pm$ 0.022 & 0.645 $\pm$ 0.014 & 83.2\% & 4.6\% & 4.1\% & $2.6\times 10^{-5}$ \\
GMM (Noise-Cal) & 0.348 $\pm$ 0.019 & 0.616 $\pm$ 0.012 & 64.8\% & 4.8\% & 7.2\% & $2.0\times 10^{-3}$ \\
NeuralSplineFlow (Noise-Cal) & 0.297 $\pm$ 0.014 & 0.605 $\pm$ 0.011 & 52.4\% & 5.4\% & 10.1\% & $1.3\times 10^{-4}$ \\
MPS / NSF / GMM (Standard, Uncal.) & 0.221--0.257 & 0.554--0.592 & 20.6--34.6\% & 4.6--5.4\% & 97.7--99.8\% & $<10^{-4}$ \\
\midrule
\multicolumn{7}{@{}l}{\textbf{(B) Simulated Upper-Limit POVM (Euclid DR1-Foundation) \& Exact Surprisal Decomposition ($\mathcal{S}_{\mathrm{total}}=\mathcal{S}_{\mathrm{marg}}+\mathcal{S}_{\mathrm{corr}}$)}} \\
\textbf{Regime / Population} & \textbf{1-Body / Baseline} & \textbf{Joint / POVM} & \textbf{Cross-Band $\mathcal{S}_{\mathrm{corr}}$} & \textbf{Gain / Role} & \textbf{90\% CI Cov.} & \textbf{Paired $p$} \\
\midrule
Euclid Red-Censored ($g,r\ge 0.65$) PR-AUC & $0.5137\pm 0.0242$ & $\mathbf{0.5599\pm 0.0292}$ & --- & $+9.0\%$ PR-AUC & --- & $3.9\times 10^{-4}$ \\
Euclid Red-Censored ROC-AUC & $0.8948\pm 0.0109$ & $\mathbf{0.9039\pm 0.0108}$ & --- & $+0.91$\,pp (5/5) & --- & $6.5\times 10^{-5}$ \\
Gaia50k \texttt{COMPACT\_COMPANION} (5-seed, PR / ROC) & 0.129 / 0.361 & 0.168 / 0.521 & \textbf{0.232 / 0.632} & $+38\%$ PR / $+27$\,pp ROC & --- & $1.4\times 10^{-4}$ \\
\quad Same-Split Two-Sided $|\Delta\mathcal{S}_{\mathrm{marg}}|$ Control & 0.167 / 0.508 & 0.168 / 0.521 & \textbf{0.232 / 0.632} & $+39\%$ PR / $+12$\,pp ROC & --- & $1.4\times 10^{-4}$ \\
Missed Dark Comp.\ Set A ($N=94$, PR / ROC) & 0.062 / 0.722 & \textbf{0.116 / 0.750} & 0.034 / 0.665 & $+87\%$ PR over 1-body & --- & $1.4\times 10^{-3}$ \\
Gaia50k \texttt{MICROLENSING} ($N=1{,}343$, PR / ROC) & 0.583 / 0.920 & \textbf{0.763 / 0.958} & 0.488 / 0.828 & $+31\%$ PR over 1-body & --- & $<10^{-4}$ \\
Cond.\ Posterior: Gaia Miss-$BP$ / Euclid Miss-$u$ & Prior RMSE 0.145 / 0.146 & \textbf{Cond.\ 0.069 / 0.129} & --- & $-52\%$ / $-12\%$ RMSE & \textbf{94.4\% / 89.1\%} & --- \\
\bottomrule
\end{tabular}%
}
\end{table*}

\begin{table*}[t]
\centering
\singlespacing
\caption{\textbf{Cross-survey five-seed benchmarks and curated anomaly-label-free recoveries across live 2026 Rubin LSST, ESA Euclid DR1-Foundation, and 106-coefficient Gaia DR4 continuous XP spectra.} Negative Euclid \texttt{object\_id} values follow the official ESA Euclid signed-declination encoding ($\mathrm{Dec}<0^\circ$).}
\label{edtab:4}
\scriptsize
\setlength{\tabcolsep}{3.2pt}
\resizebox{\textwidth}{!}{%
\begin{tabular}{@{}lcccccc@{}}
\toprule
\multicolumn{7}{@{}l}{\textbf{(A) Five-Seed Anomaly-Label-Free Cross-Survey Benchmarks (Same MPS Architecture Family, Survey-Specific Normal Training)}} \\
\textbf{Model} & \textbf{Rubin 2026 PR} & \textbf{Rubin 1:1 Mask PR} & \textbf{Euclid Hetero ROC} & \textbf{Euclid Hetero PR} & \textbf{106-D XP Full ROC} & \textbf{106-D 50\% Miss-RP ROC} \\
\midrule
\textbf{MPS ($\chi=16$, ExactCal)} & \textbf{0.985 $\pm$ 0.004} & \textbf{0.993 $\pm$ 0.004} & 0.900 $\pm$ 0.006 & 0.449 $\pm$ 0.020 & \textbf{0.756 $\pm$ 0.012} & \textbf{0.724 $\pm$ 0.013} \\
MPS ($\chi=8$, ExactCal) & 0.984 $\pm$ 0.006 & --- & \textbf{0.905 $\pm$ 0.005} & 0.465 $\pm$ 0.012 & --- & --- \\
MPS ($\chi=16$, Impute) & 0.739 $\pm$ 0.050 & 0.928 $\pm$ 0.027 & 0.868 $\pm$ 0.006 & 0.359 $\pm$ 0.013 & --- & 0.689 $\pm$ 0.007 \\
TabMAE (Transformer, Mask) & 0.924 $\pm$ 0.008 & 0.973 $\pm$ 0.012 & 0.815 $\pm$ 0.008 & 0.278 $\pm$ 0.014 & 0.736 $\pm$ 0.006 & 0.700 $\pm$ 0.004 \\
TabDiff (Diffusion, Mask) & 0.939 $\pm$ 0.006 & 0.968 $\pm$ 0.010 & 0.765 $\pm$ 0.013 & 0.282 $\pm$ 0.019 & 0.700 $\pm$ 0.002 & 0.695 $\pm$ 0.004 \\
GMM (ExactCal) & 0.852 $\pm$ 0.033 & 0.962 $\pm$ 0.030 & 0.900 $\pm$ 0.013 & \textbf{0.487 $\pm$ 0.039} & 0.686 $\pm$ 0.012 & 0.656 $\pm$ 0.010 \\
NeuralSplineFlow (MC-32 / Imp.) & 0.885 / 0.622 & --- & 0.893 / 0.868 & 0.398 / 0.321 & --- / 0.690 & --- / 0.647 \\
IsolationForest & 0.311 $\pm$ 0.015 & 0.879 $\pm$ 0.023 & 0.861 $\pm$ 0.023 & 0.342 $\pm$ 0.040 & 0.721 $\pm$ 0.009 & 0.688 $\pm$ 0.009 \\
\midrule
\multicolumn{7}{@{}l}{\textbf{(B) Curated Out-of-Fold Cross-Survey Misclassified Recoveries \& Candidates}} \\
\textbf{Catalog ID} & \textbf{Survey / Official Label} & \textbf{Obs.\ / Mag} & \textbf{Tail Rank} & \multicolumn{2}{l}{\textbf{Independent Archival Association}} & \textbf{Interpretation} \\
\midrule
\texttt{-550900262412809185} & Euclid / \texttt{gal} (Miss-$u$) & $\mathrm{VIS}{=}21.07$ & 98.7\% (100\% col.) & \multicolumn{2}{l}{Gaia QSO ($0.008''$, $z{=}1.80$), WISE $+1.25$} & Miscl.\ $z{=}1.80$ QSO (Kraus) \\
\texttt{2335673230767328321} & Euclid / \texttt{gal} ($p_{\mathrm{pt}}{=}0.036$) & $\mathrm{VIS}{=}20.41$ & 94.3\% (cross-band) & \multicolumn{2}{l}{Gaia QSO ($0.033''$, $z{=}1.03$), WISE $+0.78$} & Host-resolved $z{=}1.03$ AGN \\
\texttt{-634307093436723355} & Euclid / \texttt{gal} (Miss-$u$) & $\mathrm{VIS}{=}20.96$ & 98.1\% (99.6\% col.) & \multicolumn{2}{l}{GF21 \texttt{WDJ0413-4340} ($0.36''$, $\mu{=}38.7$)} & High-PM WD (miscl.) \\
\texttt{3143095722559872}    & Gaia XP / star pool & $G{=}16.74$ & 99.89\% OOF & \multicolumn{2}{l}{GF21 \texttt{WDJ0316+0445} ($0.06''$, $18.1$\,kK)} & Hot DA WD (shape-only) \\
\texttt{1306361548360576}    & Gaia XP / star pool & $G{=}16.93$ & 99.92\% OOF & \multicolumn{2}{l}{SIMBAD \texttt{LB 2844} (\texttt{HS?}, 0 spectra)} & Hot-subdwarf cand. \\
\texttt{171281956426219583}  & Rubin / Trans.\ (3/6b) & $g,r,i$ (18 det.) & 99.86\% SN & \multicolumn{2}{l}{Live TNS \texttt{SN 2026amom} (\texttt{Ia-91T}, $z{=}0.089$)} & Overlum.\ SN Ia ($0.14\%$ FPR) \\
\texttt{170587114058023168}  & Rubin / Hostless (2/6b) & $r,i$ (9 det.) & 96.7\% SN & \multicolumn{2}{l}{Live TNS \texttt{SN 2026uid} (\texttt{SLSN-I}, $z{=}0.936$)} & Kraus $z{=}0.94$ SLSN ($3.3\%$ FPR) \\
\bottomrule
\end{tabular}%
}
\end{table*}

\end{document}